\documentclass[11pt]{article}

\usepackage{amsmath}
\usepackage{amsfonts}
\usepackage{amssymb}
\usepackage{graphicx} 
\usepackage{multirow}
\usepackage{hyperref} 
\usepackage{subcaption} 
\usepackage{slashed} 
\usepackage{tabularx} 
\newcolumntype{L}[1]{>{\raggedright\arraybackslash} p{#1} }
\usepackage{booktabs} 
\usepackage{rotating} 
\usepackage[flushleft]{threeparttable} 
\usepackage[title]{appendix}
\usepackage{caption} 
\usepackage{titlesec} 

\usepackage{algorithm}
\usepackage{algpseudocode}

\newcommand\Algphase[1]{%
	\vspace*{-.7\baselineskip}\Statex\hspace*{\dimexpr-15pt\relax}\rule{\textwidth}{0.4pt}%
	\Statex\hspace*{-15pt}#1%
	\vspace*{-.7\baselineskip}\Statex\hspace*{\dimexpr-15pt\relax}\rule{\textwidth}{0.4pt}%
}

\usepackage{calc}
\usepackage{enumitem}

\usepackage{authblk} 
\providecommand{\keywords}[1]
{
	\small	
	\textbf{\textit{Keywords---}} #1
}

\usepackage[letterpaper,top=2cm,bottom=2cm,left=3cm,right=3cm,marginparwidth=1.75cm]{geometry}
\usepackage{setspace} 

\let\oldcases\cases
\let\oldendcases\endcases
\renewenvironment{cases}{\setstretch{1}\oldcases}{\oldendcases}

\begin{document}

\title{\textit{CoDyClust}: Constrained Dynamic Clustering for Microblog Streams}

\author[1,*]{Sophie Baillargeon}
\author[1]{Thierry Duchesne}
\author[2]{Christian Gagn\'{e}}
\author[3]{Simon Hall\'{e}}

\affil[1]{Department of Mathematics and Statistics, Universit\'{e} Laval, Qu\'{e}bec, Canada}
\affil[2]{Department of Electrical Engineering and Computer Engineering, Universit\'{e} Laval, Qu\'{e}bec, Canada}
\affil[3]{Thales Canada, Qu\'{e}bec, Canada\vspace{12pt}}

\affil[*]{Corresponding author: Sophie Baillargeon, sophie.baillargeon@mat.ulaval.ca}

\date{} 

\maketitle

\begin{abstract}

Microblogs are a rich source of information, but the large amount of data they continuously generate is challenging to exploit. Dynamically partitioning similar posts into clusters facilitates knowledge discovery from microblog streams by summarizing their content. We propose a stream clustering approach called \textit{CoDyClust}, designed to incrementally maintain a topical partition of microposts that prevents posts linked, for example, through a repost or a reply, from being separated. To our knowledge, no existing incremental micropost clustering algorithm offers this capability. CoDyClust adapts to changes in the underlying data distribution over time by letting clusters emerge, evolve, and eventually be archived once detected as inactive. By removing inactive clusters from memory, CoDyClust is able to process the data stream using bounded time and memory. Through extensive experiments on real microblog datasets, we identified configurations of CoDyClust that perform well in terms of both external and internal cluster validity, while remaining computationally efficient. Furthermore, we showed that updating clusters using mini-batches of accumulated new posts, rather than single instances, improves performance according to the F-score. Therefore, CoDyClust is well-suited for live social media monitoring: it reduces the volume of data to analyze by clustering incoming posts on the same topic, while almost never erroneously grouping unrelated posts.

\end{abstract} \hspace{10pt}



\section{Introduction}\label{sec:introduction}

Data streams from microblogs contain a noisy mix of news, advertisements and opinions provided in a compact textual form by various users, ranging from individuals to official organizations. To support decision-making, useful insights into current situations can be extracted from this wealth of real-time information. While developing a tool to facilitate such knowledge discovery, namely a social media monitoring platform \cite{Baillargeon2016} for public event detection \cite{Farzindar2015}, we had to find a way to reduce the amount of data the users would have to analyze. To this end, we chose to use data stream clustering \cite{Silva2013, Zubaroglu2021} to dynamically group similar incoming microposts together, so that a user could explore clusters of posts on the same topic rather than individual posts. 

In general, data stream clustering must deal with many challenges \cite{Mansalis2018}, including limited processing time to dynamically cluster data instances arriving continuously; limited memory while the size of the stream is unbounded; and non-stationary data distribution, in other words, concept drift \cite{Zubaroglu2021}. In our specific context of clustering microposts for a social media monitoring platform, additional restrictions arise. First, data instances are short text messages using a vocabulary evolving over time. Second, instead of discarding microposts after they have been clustered, we need to keep them in memory as long as they are the subject of an active discussion, so that the platform users can interactively explore the data at the instance level. Lastly, we want to ensure that a post generated using a microblogging feature to repost, reply to, or quote another message is put in the same cluster as that message. Note that reposts are duplicates, since they copy another post without adding any new content; whereas replies and quote posts, which we call \textit{reaction posts}, are new text messages that form threads, i.e., conversations, with the posts to which they react.

Because of these unique challenges, classical data stream clustering algorithms, such as BIRCH \cite{Zhang1996}, CluStream \cite{Aggarwal2003}, and DenStream \cite{Cao2006} (see \cite{Silva2013, Mansalis2018, Carnein2019, Zubaroglu2021} for surveys), cannot be applied directly to our problem. Some algorithms proposed in the literature, which are reviewed in Section \ref{sec:relatedWork}, were designed specifically for the clustering of microposts, but none of them guarantees that posts forming conversations are clustered together while processing data dynamically. Since no existing algorithm could fully solve our problem, we developed a new algorithm that addresses all the challenges mentioned above.

This algorithm, called \textit{CoDyClust}, short for \textit{Co}nstrained \textit{Dy}namic \textit{Clust}ering, is based on a highly configurable, multilevel, batch-incremental \cite{Read2025} clustering framework. At a given periodicity, CoDyClust assigns newly arrived data instances to existing clusters when they are similar enough, which sometimes causes clusters to merge, and creates new clusters otherwise. Meanwhile, it ensures that posts belonging to the same conversation are grouped into the same cluster through semi-supervised constrained clustering \cite{Gonzalez2025}, adapted for streaming data. When CoDyClust detects that a cluster is inactive, it removes the cluster from memory, thereby managing the unbounded volume of incoming data. By allowing clusters to emerge, evolve, and then disappear, CoDyClust is able to adapt to concept drift, whether sudden, gradual or incremental \cite{Zubaroglu2021}. In-depth experiments were conducted on real microblog streams to identify the best configurations for CoDyClust according to external and internal Cluster Validity Indices (CVI) \cite{Arbelaitz2013}, as well as to compare batch-incremental clustering to instance-incremental clustering, which is a baseline approach in microposts clustering.

The organization of this paper is as follows: related work is reviewed in Section \ref{sec:relatedWork}, our novel method is presented in Section \ref{sec:methods}, experiments are described in Section \ref{sec:experiments} and experimental results are reported and discussed in Section \ref{sec:results}. This paper also comes with appendices containing technical details about the implementation of CoDyClust, additional experimental results, and a description of automatic hyperparameter tuning strategies that we developed for CoDyClust, which constitute a subsidiary contribution of our work.


\section{Related Work}\label{sec:relatedWork}

The literature review presented here focuses on unsupervised or semi-supervised partitioning approaches to discover underlying patterns in microblog streams. Partitional clustering aims to divide a dataset into disjoint homogeneous clusters. With microblog datasets, the objects on which homogeneity is assessed can be users, textual elements extracted from posts or entire posts. Microblog users are clustered for various purposes, for example detecting spammers \cite{Miller2014}, improving user recommendation \cite{Zhao2016} or identifying undecided voters \cite{Cheng2022}. But more often than not, the goal of clustering applied to microblog data is to detect events \cite{Imran2015}, and clusters of similar objects are seen as events or topics. Event detection methods that propose to cluster words \cite{Weng2011}, hashtags \cite{Feng2015}, keywords \cite{Singh2021}, n-grams \cite{Aiello2013, Parikh2013} or text segments \cite{Li2012} from microblog posts fall into the category of ``feature-pivot'' techniques \cite{Farzindar2015}. The textual elements are considered alike if they present similar patterns of appearance \cite{Weng2011, Parikh2013, Li2012} or if they co-occur \cite{Feng2015, Singh2021, Aiello2013, Parikh2013}. Other event detection methods from microblog data are rather classified as ``document-pivot'' techniques \cite{Farzindar2015}, since they treat posts in their entirety as objects to cluster. In the remainder of this section, we focus on such methods that are comparable to CoDyClust, which also perform clustering on whole posts. Table \ref{tab:survey} in Appendix \ref{app:relatedwork} summarizes the related work compared in this section, of which none meets the requirement of operating incrementally while dealing with duplicates and reaction posts.

\paragraph*{Full-batch versus Incremental Processing} Some micropost clustering approaches are intended for retrospective analysis and process static datasets of previously published posts using full-batch clustering methods \cite{Arin2018, Ibrahim2018, Curiskis2020, Cao2024}. Other approaches also perform a full-batch processing, but they repeat this processing over consecutive non-overlapping time windows \cite{Ifrim2014, Petkos2014} or over overlapping sliding windows \cite{Knittel2022}. Therefore, they can monitor new patterns in a live stream of microposts, but the clustering they create is rebuilt from scratch at each processing iteration. Otherwise, most authors of micropost clustering approaches prefer to incrementally update the clusters over time, by adding new posts to existing clusters, creating new clusters as needed, and, sometimes, merging or splitting clusters. We adopt here the definition of incremental learning proposed by Read and \v{Z}liobait{\.e} \cite{Read2025}, adapted for a clustering task: ``the [clusters are] updated at any point in time $t$, based on any number and combination of [data instances]''. So the cluster updates can be conducted using only one post at a time in an instance-incremental manner \cite{Sankaranarayanan2009, Petrovic2010, Phuvipadawat2010, Becker2011, Aggarwal2012, Kumar2015, Wang2015, Comito2019, Hasan2019, Fei2023}, or, as CoDyClust does, using mini-batches of posts \cite{Unankard2015, Repp2018, Di2021}.

\paragraph*{Unbounded Volume of Incoming Data} An important issue with streaming datasets is the progressively increasing volume of data, which eventually becomes too large for the computer's memory if not properly managed. Some solutions proposed in the literature involve deleting individual posts when the number of posts \cite{Petrovic2010} or groups of reposts \cite{Repp2018} kept in memory rises above a threshold. Other solutions rely on removing entire clusters from memory, often archiving them on disk to allow retrospective data exploration. For example,  Aggarwal and Subbian \cite{Aggarwal2012} set a maximum number of cluster $k$ and remove the least recently updated cluster when a new cluster must be created after $k$ has been reached. In addition to the time since the last arrival \cite{Aggarwal2012, Kumar2015, Comito2019, Hasan2019}, some approaches use the time since cluster creation \cite{Unankard2015, Fei2023} or since the average arrival time \cite{Sankaranarayanan2009, Wang2015} to select clusters to remove. Often, cluster removal is triggered when the value of this same time variable exceeds a certain threshold for a cluster, therefore considered inactive. Kumar et al. \cite{Kumar2015} use a Poisson process model on post arrivals to determine a value for that threshold, and CoDyClust expands on this latter solution.

\paragraph*{Duplicated and Reaction Posts Solution} Few authors of micropost clustering approaches address the challenge of dealing with duplicated and reaction posts. Some recommend removing reposts \cite{Alnajran2017, Repp2018, Di2021}; others treat duplicated and reaction posts as regular posts for clustering, but use their counts as a measure of popularity for other processing \cite{Phuvipadawat2010, Becker2011, Di2021}. Petkos et al. \cite{Petkos2014}, who analyzed microposts using a full-batch approach, proposed grouping duplicates together, thereby reducing the number of units to be clustered, while constraining posts to be clustered with their replies, if any, through a multi-level aggregation process. CoDyClust builds on the same ideas, but adapts them to an incremental clustering framework.

\paragraph*{Clustering Method}  Many approaches compared here \cite{Petkos2014, Sankaranarayanan2009, Petrovic2010, Phuvipadawat2010, Becker2011, Aggarwal2012, Kumar2015, Unankard2015, Wang2015, Comito2019, Hasan2019} form clusters using some variant of what Duda et al. \cite{Duda2000} call the leader-follower algorithm. With this algorithm, the nearest cluster of each new post is identified. If the dissimilarity between the post and that cluster is below a certain threshold, the post is added to the cluster; otherwise a new cluster is created. Various other dissimilarity-based clustering methods were employed to partition microposts, and could be used by CoDyClust, including different versions of Hierarchical Agglomerative Clustering (HAC) \cite{Curiskis2020, Ifrim2014}, DBSCAN \cite{Ibrahim2018, Fei2023}, $k$-means \cite{Ibrahim2018, Curiskis2020, Knittel2022}, $k$-medoids \cite{Curiskis2020}, non-negative matrix factorization \cite{Curiskis2020} and clustering based on evolutionary game \cite{Di2021}. Lastly, some approaches reviewed exploit graph theory: after constructing a graph in which the nodes correspond to the microposts, these nodes are divided into disjoint clusters using a graph clustering method, e.g. spectral clustering \cite{Ibrahim2018} or structural entropy minimization \cite{Cao2024}. Methods used in related work to calculate dissimilarities are discussed in Appendix \ref{app:relatedwork}.

\paragraph*{Automatic Hyperparameter Tuning} Clustering methods employed for micropost partitioning all have at least one hyperparameter. For example, HAC needs a threshold to choose a partition among the hierarchy of partitions returned, and $k$-means requires the selection of the number of clusters. In related work reviewed here, hyperparameters are either fixed manually or the impact of their values is evaluated in experiments. None of these studies propose ways to tune hyperparameters without human intervention. We fill this gap by proposing strategies to perform automatic tuning of hyperparameters.

\paragraph*{Event Detection} As already mentioned, the clustering of microposts is often aimed at event detection. To achieve this goal, some authors rank clusters using a relevance score \cite{Ifrim2014, Petkos2014, Petrovic2010, Phuvipadawat2010, Repp2018}, filter out non-newsworthy event clusters \cite{Hasan2019}, or trigger an alarm when a threshold is reached on a score quantifying the user diversity \cite{Kumar2015} or the burstiness of clusters (sudden increase in activity level) \cite{Aggarwal2012, Unankard2015, Comito2019, Fei2023}. In some systems, supervised classifiers are trained and then used either after clustering, to tag clusters as events or not \cite{Becker2011, Aggarwal2012} or before clustering, to filter out posts that are unlikely to be related to an event \cite{Sankaranarayanan2009, Repp2018}. This pre-filtering of noisy data can also be based on simpler rules \cite{Hasan2019, Di2021, Fei2023}. In this paper, we focus solely on micropost clustering, whatever its ultimate purpose.


\section{Methods}\label{sec:methods}

In this section, we present the fundamental principles underlying CoDyClust, its general operation, and the configurations tested in experiments. Implementation details can be found in Appendix \ref{app:methods}.

\subsection{CoDyClust's Multilevel Aggregation Structure}\label{sec:agg}

To create clusters of similar posts while taking into account duplicated and reaction posts, CoDyClust uses the following intermediate aggregation levels:
\begin{enumerate}
	\item \textit{group of reposts}: set of posts containing an original post and all of its reposts published so far;
	\item \textit{bundle}: set of groups of reposts forced to be together since they belong to the same conversation.
\end{enumerate}
So posts are stored into groups of reposts to eliminate duplication. Then, groups of reposts are agglomerated into bundles to prevent the conversations from scattering. Ultimately, bundles are gathered into clusters, the final partition.

\subsubsection*{Groups of Reposts to Deal with Duplication}

The incoming data instances processed by CoDyClust are microposts, and many of them are duplicates instead of original posts. In order to save memory space, CoDyClust rearranges and stores posts by groups of reposts, often more shortly called groups. This first aggregation level also allows faster dynamic clustering by avoiding uselessly repeating language processing on duplicated text and by reducing the amount of dissimilarity calculations required. We consider groups as the non-duplicated primary units to be clustered.

\subsubsection*{Bundles to Deal with Related Posts}\label{sec:bundles}

In a microblog stream, some posts react to other posts, therefore continuing a conversation instead of initiating a new one. This is the case for replies, which are responses to a post, and quotes, which are commented reposts. Unlike reposts, these reaction posts contain a new text message, so they are not duplicates. 

We use pairwise must-link constraints \cite{Wagstaff2001} to force groups containing posts belonging to the same conversation to end up in the same cluster. To identify these constraints, we define a \textit{list of related posts} for each group of reposts as the set of IDs for:
\begin{itemize}[topsep=2pt,itemsep=1pt,partopsep=1pt,parsep=1pt]
	\item the group's original post ($d_o$);
	\item the post replied to, if $d_o$ is a reply;
	\item the post commented, if $d_o$ is a quote;
	\item the posts referred to by their URLs, if $d_o$ contains the URLs of other posts;
	\item all reposts of the aforementioned posts, if any.
\end{itemize}
Note that related posts are defined more broadly than reaction posts, since they include not only replies and quotes but also posts containing the URL of another post (that we could see as informal quotes). Must-link constraints are imposed for pairs of groups having at least one common ID in their lists of related posts. Since no prior information indicates that certain pairs of groups should be assigned to different clusters, no cannot-link constraints \cite{Wagstaff2001} are imposed. CoDyClust ensures that pairs of groups between which must-link constraints were identified are assigned to the same cluster by grouping them into what we call \textit{bundles}, then by performing the final partitioning on these bundles. This type of multilevel aggregation structure was also adopted by Petkos et al. \cite{Petkos2014}, but within a full-batch processing approach.

\subsection{CoDyClust's Incremental Data Processing Framework}\label{sec:framework}

In accordance with its multi-level aggregation structure, CoDyClust clusters microposts batch-in\-cre\-men\-tal\-ly \cite{Read2025}. The first posts from a stream whose monitoring begins are used to form an initial partition, then this partition is periodically updated with a small batch of new posts formed by accumulating incoming instances into a buffer. Since these batches are collections of microposts published within the same time window, we chose to call them \textit{segments}. Some refer to these collections as \textit{chunks} \cite{Gonzalez2025}, while others call them \textit{mini-batches} \cite{Repp2018} or \textit{micro-batches} \cite{Di2021}. During a batch update of the partition, CoDyClust attempts to integrate posts from the new segment into clusters that were formed with previous segments and that are still active (i.e., not yet archived). If a new message is a repost of, or is related to, a message belonging to an active cluster, it automatically joins that cluster. Otherwise, the new message is added to the active cluster to which it is most similar, but only if that similarity exceeds a certain threshold. New clusters are formed with the new messages that could not be classified into the preexisting clusters.

Algorithm \ref{algo:main} provides a technical description of CoDyClust's data processing framework. It takes as input a stream of microposts continuously arriving and the chosen approach configuration, noted $\Theta$. This algorithm handles the batch-incremental processing, dividing the stream into segments over non-overlapping and contiguous time windows. The user controls the frequency of cluster updates by specifying in $\Theta$ the criterion for considering a segment complete: either a certain time period that must elapse or a certain number of new posts that must be received. The processing performed during a call to the subroutine \textsc{process\_segment} is presented in Section \ref{sec:processingSteps}. After processing a segment, if some clusters were declared inactive, they are removed from memory and archived to keep the data volume manageable. Also, hyperparameter tuning is performed at the beginning of a stream monitoring. While this tuning is in progress, many partitions are produced: one for each node of the hyperparameter value search grid, noted $H$. Computations to select hyperparameter values are also conducted during that period with the subroutine \textsc{tune\_hyperparameter}. More information about automatic hyperparameter tuning is given in Section \ref{sec:autoTuning}, but technical details about that part are only provided in Appendix \ref{app:autoTuning}.

\medskip

\begin{algorithm}[!htbp]
	\small
	\caption{CoDyClust's main Framework}\label{algo:main}
	\begin{algorithmic}[1]
		\Require stream of microposts and configuration $\Theta$
		\Ensure returns $A$, the clustered active part of the stream, and $I^\slashed{a}$,  information about the inactive part of the stream
		\State Initialize $A$, $I^\slashed{a}$ and $H$, the hyperparameter value search grid, according to $\Theta$
		\Repeat
		\State Accumulate incoming posts into a new segment $s_w$
		\If{$s_w$ is complete according to $\Theta$}
		\State $C^\slashed{a}_w =$ \Call{process\_segment}{$s_w$, $A$, $I^\slashed{a}$, $H$, $\Theta$}
		\State Archive $C^\slashed{a}_w$, the clusters declared inactive
		\If{$H$ contains more than one $\mathit{node}$}
		\State \Call{tune\_hyperparameter}{$A$, $H$, $\Theta$}
		\EndIf
		\EndIf
		\Until stream processing is terminated\\
		\Return $A$ and $I^\slashed{a}$
	\end{algorithmic}
\end{algorithm}

\subsubsection{Steps in Segment Processing}\label{sec:processingSteps}

The processing of a stream segment, presented in Algorithm \ref{algo:processSegment}, is divided into four steps. The first three steps together lead to dynamic multi-level aggregation. Step 1 updates groups of reposts: new posts either form new groups or join groups in active clusters. During step 2, groups are partitioned into bundles according to must-link constraints. A dissimilarity-based clustering is performed in step 3 with new bundles and active clusters. Step 4 is an implementation of a forgetting mechanism to deal with the ever-increasing data volume. Here is an outline of each step (subroutines called in Algorithm \ref{algo:processSegment} are detailed in Appendix \ref{app:subalgo}).

\medskip

\begin{algorithm}[!htbp]
	\small
	\caption{\textsc{process\_segment} from CoDyClust}
	\label{algo:processSegment}
	\begin{algorithmic}[1]
		\Require $s_w$, $A$, $I^\slashed{a}$, $H$, $\Theta$
		\Ensure updates $A$ and $I^\slashed{a}$, returns inactive clusters $C^\slashed{a}_w$  
		\State Initialize $P_w$ to store processing information
		\State Update time info in $A$
		\State \Call{group\_duplicates}{$s_w$, $A$, $P_w$}
		\Comment{Step 1}
		\State \Call{apply\_constraints}{$A$, $P_w$}
		\Comment{Step 2}
		\ForAll{$\mathit{node}$ in $H$}
		\Comment{Step 3}
		\State \Call{perform\_clustering}{$A$, $P_w$, $\mathit{node}$, $\Theta$}
		\EndFor
		\If{$H$ contains only one $\mathit{node}$}
		\Comment{Step 4}
		\State $C^\slashed{a}_w =$ \Call{detect\_inactive\_clusters}{$A$, $I^\slashed{a}$, $\Theta$}
		\Else
		\State $C^\slashed{a}_w = \{\}$
		\EndIf\\
		\Return $C^\slashed{a}_w$
	\end{algorithmic}
\end{algorithm}

\paragraph*{Step 1:} For each new post, we define the ID of the group it belongs to from the ID of its original post in case of a repost, otherwise the post's own ID. If a group having the same ID already exists in the active part of the stream $A$, the post is added to it, otherwise a new group is initialized with the post. Group attributes are updated based on new posts; for instance, the terms associated with a group are extracted from the text of that group's first post (see Appendix \ref{app:NLP}).

\paragraph*{Step 2:} Based on the lists of related posts (see Section \ref{sec:bundles}) from the active groups, which were updated for new posts in step 1, must-link constraints for common related posts are identified and bundles are updated accordingly in step 2. Every new group ends up in a bundle, either new or already present in $A$.

\paragraph*{Step 3:} Active clusters, which agglomerate bundles by topic, are updated during step 3. If hyperparameter tuning is in progress, the search grid $H$ contains more than one node and a separate clustering is performed for each node using the clustering method specified in $\Theta$ and the method's hyperparameter values provided by the node. The data units clustered during step 3 are the new bundles and the active clusters combined into an initial set. The clustering is performed based on a dissimilarity matrix between all pairs of units in this initial set. Initializing the clustering process from active clusters, rather than active bundles, enables incremental update of the clusters instead of a full rebuild from scratch. According to the clustering labels obtained, active clusters can stay unchanged, merge with others or be expanded with new bundles. New clusters can also be created if new bundles are not similar enough to active clusters according to hyperparameter values.

\paragraph*{Step 4:} Lastly, if hyperparameter tuning is not ongoing, inactivity detection is conducted. The activity model for each cluster in $A$ is updated and used, together with thresholds specified in $\Theta$, to identify inactive clusters. These are removed from the active stream $A$, but information concerning them is kept in $I^\slashed{a}$.

\paragraph*{Example of stream processing with CoDyClust :}

\begin{sidewaysfigure}[!hbtp]
	\centering
	\includegraphics[width=\linewidth]{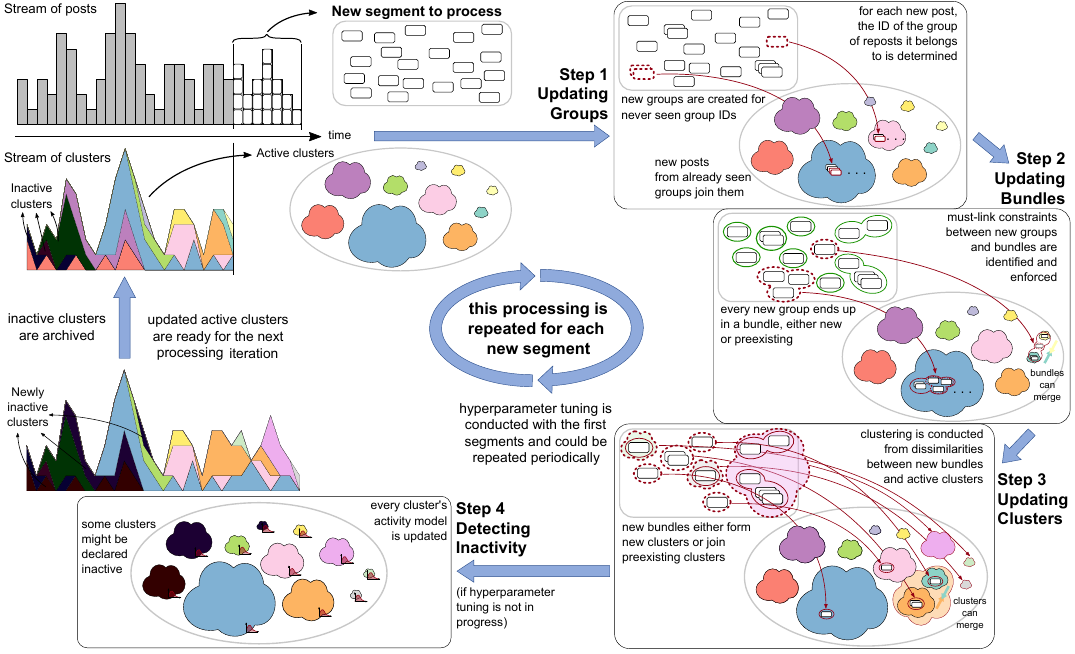}
	\caption{Schematic representation of CoDyClust's cyclic data processing framework with a fictional example of microblog stream.}
	\label{fig:overallApproach}
\end{sidewaysfigure}

Figure \ref{fig:overallApproach} illustrates the four processing steps in the cyclic operation of CoDyClust. It shows a fictional example of microblog stream, whose active part contains 10 clusters at the beginning of a processing iteration. A segment with 20 new posts is ready to be processed. These posts belong to 16 different groups of reposts, among which two had already been seen. Therefore, some new posts join active clusters in step 1. After identifying must-link constraints, the new groups are partitioned into 10 bundles, of which two were preexisting, again causing the prompt assignation of some new posts to clusters in step 2. Since one of the new bundles is simultaneously linked to bundles belonging to two different active clusters, those clusters must merge in order to satisfy the constraints. During step 3, a dissimilarity-based clustering is performed, resulting in four clusters receiving new bundles, two clusters merging and three clusters being created, to now have 11 active clusters. Next, supposing that in this example the hyperparameter tuning is not in progress, the activity models of active clusters are updated and two are declared inactive, then archived. At this point, CoDyClust is ready for its next iteration.

\subsubsection{Automatic Hyperparameter Tuning}\label{sec:autoTuning}

Whatever dissimilarity-based clustering method is used in step 3, it involves at least one hyperparameter. The values given to the hyperparameters have an important impact on the results, from forming a single large cluster to placing every starting unit in a separate cluster. Suitable values must be chosen wisely for each dataset monitored to obtain an appropriate clustering. We want this choice to be made as quickly as possible and without human intervention.

We propose to perform a dynamic grid search at the beginning of a stream monitoring, when the data volume is small and the processing is fast. A node in the grid represents a combination of hyperparameter values. During the search, one clustering is produced for each node. Periodically, indices quantifying the quality of the clusterings and their aggregation levels are measured. The dynamic search is divided into stages, at the end of which nodes of the grid are discarded using these indices. The first stage aims to quickly discard non-promising nodes, in order to reduce computation time. After the last search stage, a single node, the best one according to a chosen criterion, is kept and used until further notice. In future works, CoDyClust could easily be enhanced by enabling it to periodically re-tune hyperparameters in order to adapt to a potential concept drift. To avoid cluttering this paper, all explanations regarding the implementation of automatic hyperparameter tuning are provided in Appendix \ref{app:autoTuning}.

\subsection{CoDyClust's Configuration}\label{sec:config}

CoDyClust, through its configuration, is highly flexible. We conducted experiments to compare the performance of CoDyClust under various potential settings that we considered viable for practical application. In this section, information required to understand the configurations tested is presented. Keep in mind that configurations other than those tested could easily be integrated into CoDyClust.

\subsubsection{Data Unit Representations}\label{sec:repres}

To build text representations for groups of posts so that we could calculate dissimilarities between them, we tested only term vector models capable of adapting to changing topics. Since we did not want to rely on pretrained language models, which would add complexity to the calculations, could slow them down, and might induce noise, we did not include any neural network-based text embedding method \cite{Patil2023, Incitti2023} in our experiments. Besides, with microblog streams, simple term vector models have been found to perform better than more recent embeddings in certain tasks \cite{Wang2020, Mazoyer2024}. Here is a step-by-step description of how representations of data units are constructed for the configurations tested in the experiments.

\paragraph*{Term Frequencies in Groups of Reposts :}

The text attribute is non-redundant at the group of reposts level. For each group, terms are extracted from its text using common NLP techniques \cite{Jurafsky2009}. This text can contain, among other things, hashtags, user mentions, shortened URLs, truncated words, emoticons, and emojis. We process all of these during a text cleaning and tokenization step, described in Appendix \ref{app:NLP}, returning a list of words. Then, stop words are removed and remaining words are stemmed, giving the final terms forming the bag-of-words representation of the group. For each term $\tau$, its frequency $f_{\tau, g}$ is taken as its number of occurrences in the group $g$.

\paragraph*{Term Frequencies in Units to Be Clustered :}

Units to be clustered are new bundles and active clusters, which are sets of groups of reposts. To represent one of these units, we pool the representations of all of the groups it contains. For each term $\tau$, its frequency in the global representation of a unit $u$ is defined as $f_{\tau, u} = \sum_{g \in u} f_{\tau, g} n_g$, where $f_{\tau, g}$ is the frequency of $\tau$ in group $g$ and $n_g$ is the number of posts in group $g$, acting here as a weight giving $g$ an importance proportional to its size. When comparing two units to be clustered, we compare their global representations rather than comparing all their groups in pairs, with one group from each unit, then aggregating the results. This reduces computational complexity.

\paragraph*{Constrained Groups Weight in Representations :}

The expression \textit{constrained group} was chosen to designate a group of reposts clustered under a must-link constraint. We noticed that constrained groups are often uninformative or off-topic, so they might induce noise in the unit they joined under constraints. In our experiments, we considered ignoring their texts when constructing the representation of their units. To implement this idea, we redefined term frequencies in units as $f_{\tau, u} = \sum_{g \in u} f_{\tau, g} n_g \iota_g$, where second group weights $\iota_g$ are added. To disregard constrained groups in representations, $\iota_g$ is set to 0 if $g$ is constrained and 1 otherwise (subject to exceptions detailed in Appendix \ref{app:repres}).

Note that disregarding constrained groups in representations is not the same as filtering-out constrained groups before the clustering. The latter would not allow these groups to be clustered. What we want is the option not to consider constrained groups in dissimilarity calculation, but to still keep them in the clusters so that all groups belonging to the same conversation can be found in one place. Furthermore, a side benefit of not considering constrained groups in the representations is that it reduces their size, which slightly speeds up the calculations.

\paragraph*{Unit Representations :}

Representations for all units to be clustered are gathered in a Document-Term Matrix (DTM). That matrix, typically sparse, has one row per unit and one column per term appearing in the active portion of the stream. We experimented with two definitions for the DTM: binary presence indicators (0/1) and tf-idf (term frequencies-inverse document frequencies \cite{SparckJones1972}) weights (formulas in Appendix \ref{app:repres}). In the latter, frequent terms are weighted down because they are considered less informative than rare terms.

\subsubsection{Dissimilarity Calculation}\label{sec:dissimMeasures}

To calculate dissimilarities, we selected two measures widely used in NLP, both having $[0, 1]$ as domain. We compared the Jaccard dissimilarity with a binary DTM and the cosine dissimilarity with a tf-idf DTM. We also tested an adjusted version of the cosine dissimilarity on tf-idf in which the dissimilarity is fixed to 1 when units compared have only one term in common. This adjustment is inspired by Sankaranarayanan et al. \cite{Sankaranarayanan2009} who claim that a single term should not cause a post to be added to a cluster because terms entering into a dynamic corpus for the first time have large tf-idf values, whatever their relevance. Mathematical definitions are given in Appendix \ref{app:dissim}.

\subsubsection{Dissimilarity-Based Clustering Method}\label{sec:batchClust}

Once the dissimilarity matrix between new bundles and active clusters has been obtained, step 3 of a segment processing is completed by performing a clustering based on this matrix. To do so, any clustering method capable of working with an arbitrary dissimilarity matrix can be used. However, since microblog streams are non-stationary and new topics arise, we want the number of clusters to be able to vary between processing increments. So in our experiments, we did not consider clustering methods for which the number of clusters is a hyperparameter (e.g., $k$-means or Gaussian mixture models), because it would remain constant for many consecutive increments.

We tested two clustering methods meeting the requirements: Hierarchical Agglomerative Clustering (HAC) and DBSCAN. HAC returns a hierarchy of partitions, which can be visualized with a dendrogram, but we cut this dendrogram at a certain height to obtain a flat partition. The hyperparameter introduced this way can remain fixed between increments without preventing the number of clusters from varying. We experimented with three HAC linkages: single, complete and weighted average (WPGMA) \cite{Everitt2011}, which are all appropriate with starting data units of various sizes represented in a possibly non-Euclidean space. Concerning DBSCAN, a density-based clustering algorithm designed to discover clusters of arbitrary shape \cite{Ester1996}, it reports as outliers units in low-density regions. Since we want every unit to be included in a cluster, we consider outlier units as singleton clusters, which could receive new posts in future processing iterations.

\subsubsection{Cluster Inactivity Detection}\label{sec:inactivityDetection}

The forgetting mechanism used by CoDyClust requires an activity model for clusters. We suppose that the number of posts joining a cluster $c$ in any time interval behaves according to a homogeneous Poisson process with rate $\lambda_c$. From that stochastic model, we have that $\mathsf{W}_c$, the waiting time between successive post arrivals in cluster $c$ follows an exponential distribution with parameter $\lambda_c$. Therefore, the probability of having to wait longer than $\mathsf{w}$ time units before a new post joins this cluster is
$$p_c(\mathsf{w}) = P(\mathsf{W}_c > \mathsf{w}) = \exp(-\lambda_c \mathsf{w}).$$

The use of a homogeneous Poisson process to model arrivals in a cluster was inspired by Kumar et al. \cite{Kumar2015}, but we propose here a new rule to declare a cluster inactive. Let $\delta_c$ be the time elapsed since the last post arrival in cluster $c$. We estimate the probability that the waiting time before a new post joins the cluster will be greater than  $\delta_c$ by
$$\widehat{p}_c(\delta_c) = \exp(-\hat{\lambda}_c \delta_c) = \exp(-\delta_c/\bar{\mathsf{w}}_c),$$
where $\bar{\mathsf{w}}_c$ is the average of post interarrival times in cluster $c$ and $\hat{\lambda}_c = 1/\bar{\mathsf{w}}_c$ is the maximum likelihood estimator of $\lambda_c$ over the observation period ranging from the first to the last arrival in the cluster. The estimated probability $\widehat{p}_c(\delta_c)$ is iteratively updated, for every cluster in the active stream, at the end of the processing of each segment, if hyperparameter tuning is not in progress. When $\widehat{p}_c(\delta_c)$ becomes as low as a certain threshold (e.g., 0.05), cluster $c$ is declared inactive.

In addition to this probability threshold, two other inactivity detection thresholds are specified in the configuration $\Theta$. The first one is a time threshold preventing clusters from being archived too quickly; a cluster cannot be declared inactive if the time elapsed since the publication of its oldest post is below that time threshold. Moreover, no inactivity detection is performed at the beginning of a stream monitoring, for a certain period which must at least cover the time required to perform hyperparameter tuning. This period is defined according to a minimal number of posts processed, which constitutes the post count threshold.

Inactivity is detected in order to identify the portion of the dataset that we can remove from memory without compromising cluster quality. Archiving units prevents the calculations from becoming too slow for the stream velocity and the data volume from becoming too large for the computer's memory. Thresholds leading to early inactivity detection (large probability threshold but small time and post count thresholds) are needed for low memory resources. Removing clusters also allows to adapt to the evolving nature of a microblog stream, with topics emerging and eventually dying out.


\section{Experiments on Real Datasets}\label{sec:experiments}

We conducted experiments on real datasets to compare the performance of CoDyClust across a wide range of configurations, including one equivalent to a baseline method.

\subsection{Datasets}\label{sec:datasets}

Four real datasets from Twitter, which has been renamed X since the data was acquired, were used in our experiments. These datasets, described in Table \ref{tab:datasets}, differ in their theme, velocity and mix of post types. The Riot stream was collected in 2015, when Twitter limited texts to 140 characters, whereas the other streams were acquired in 2018 under a 280-character limit. Riot thus has a lower average number of terms per post. In addition, the 3102 posts in the Riot dataset that were published on August 30, 2015, were categorized by topic by four human annotators. That date was chosen because many protest-related events occurred around the world that day. Without considering irrelevant labels, 79 clusters were manually formed, containing 992 initiating groups of reposts. Even though we experimented on fully available static datasets, dynamic processing was simulated by dealing with microposts incrementally, in chronological order.

\begin{table}[!hbtp]
	\centering\small
	\begin{threeparttable}
	\caption{Datasets Used in Experiments (all one-week long streams from Twitter)}
	\label{tab:datasets}
	\begin{tabular}{r|rrrr}
		\toprule
		& & & \textbf{Public} &  \\
		\textbf{Name} & \textbf{Riot} & \textbf{Protest} & \textbf{Transport} & \textbf{Airlines}
		\\ \toprule
		\textbf{Region} & Worldwide & Canada & Canada & Worldwide \\
		\textbf{Start Date} & 2015-08-24 & 2018-10-03 & 2018-11-24 & 2018-12-01 \\
		\textbf{Annotation} & last 24h & \textit{none} & \textit{none} & \textit{none} \\ 
		\specialrule{0.4pt}{1pt}{2pt}
		\textbf{\# Posts} & 22 898 & 76 276 & 12 775 & 172 390 \\
		\textbf{\% Reposts} & 53.55 & 73.13 & 36.85 & 44.32 \\ 
		\specialrule{0.4pt}{1pt}{2pt}
		\textbf{\# Groups} & 11 095 & 21 262 & 8 244 & 99 016 \\
		\textbf{\% Constrained Groups} & 10.41 & 36.71 & 41.10 & 38.16 \\
		\specialrule{0.4pt}{1pt}{2pt}
		\textbf{Average \# Terms per Post} & 10.12 & 13.59 & 14.11 & 12.93 \\
		\bottomrule
	\end{tabular}
	\begin{tablenotes}
		\footnotesize
		\item [] Where \# = ``number of'' and \% = ``percentage of''
		\item [] Time zone used: Eastern Time, Daylight (UTC-4) or Standard (UTC-5)
	\end{tablenotes}
	\end{threeparttable}
\end{table}

\subsection{Experimental Factors}\label{sec:factors}

The experimental factors under study, which are listed along with their tested levels in Table \ref{tab:factors}, are configurable features of CoDyClust. We could have experimented with other configurable features (e.g., text representation methods) and other values for them (e.g., more clustering methods), but we focused on the configurations identified in Section \ref{sec:methods}.

\begin{table}[!hbtp]
	\centering\small
	\caption{Experimental Factors and their Levels}
	\label{tab:factors}
	\begin{tabular}{lll}
		\toprule
		 & \textbf{Factor} & \textbf{Levels}
		\\ \toprule
		F1 & Size of the first & - same size as other segments \\
		& segment & - large (3k posts)
		\\ \specialrule{0.4pt}{1pt}{2pt}
		F2 & Size of & \multirow{3}{*}{
			\begin{tabular}{@{}ll@{}}
				- 50 posts & \multirow{2}{*}{\textit{Levels added subsequently:}}\\
				- 500 posts & \multirow{2}{*}{1, 10, 25, 100, 250 posts}\\
				- 1k posts &
			\end{tabular}
		}  \\
		& subsequent & \\
		& segments & 
		\\ \specialrule{0.4pt}{1pt}{2pt}
		F3 & Constrained groups & - false (disregarded in representations) \\
		& consideration & - true (considered in representations)
		\\ \specialrule{0.4pt}{1pt}{2pt}
		F4 & Dissimilarity & - Jaccard on binary representations \\
		& measure & - cosine on tf-idf representations \\
		& & - adjusted cosine on tf-idf representations
		\\ \specialrule{0.4pt}{1pt}{2pt}
		F5 & Clustering & - complete linkage HAC \\
		& method & - WPGMA HAC \\
		& & - single linkage HAC \\
		& & - DBSCAN
		\\ \specialrule{0.4pt}{1pt}{2pt}
		F6 & Inactivity & - late detection \\
		& detection & - early detection
		\\ \bottomrule
	\end{tabular}
\end{table}

The first two factors relate to the division of segments, which was based on post counts to ensure comparability between streams with different velocities. With F1, we tested using a first segment larger than the others under the hypothesis that improving the accuracy of starting clusters and initial estimates of the document frequencies for tf-idf representations could result in a better clustering. Different sizes of subsequent segments were compared using F2. Initially, the levels 50, 500, and 1k posts were tested for this second factor; subsequently, the study of the effect of  F2 was expanded by adding the levels 1, 10, 25, 100, and 250 posts. Factor F3 allowed us to evaluate the effect of disregarding constrained groups when building the representations of bundles and clusters. Through factors F4 and F5, the three dissimilarity measures and the four clustering methods presented in section \ref{sec:config} were compared. Finally, we investigated two sets of inactivity detection thresholds with F6. The first set includes a threshold of 0.0001 on the probability $\widehat{p}_c(\delta_c)$ (see Section \ref{sec:inactivityDetection}) plus at least 48 elapsed hours and 30k posts processed before inactivity detection begins. The second set includes a 0.05 probability, 24-hour time and 15k post count thresholds, resulting in earlier inactivity detection than the first set of thresholds.  Note that the Public transport dataset is too small ($<$15k posts) to be used for testing any of the two levels of factor F6 and the Riot dataset is too small (between 15k and 30k posts) to test late inactivity detection.

\subsection{Experimental Responses}\label{sec:responses}

Through experiments, we aimed to identify CoDyClust configurations that produce high-quality clustering while remaining computationally efficient. To quantify this efficiency, computational times were measured and the total number of groups of reposts (or primary data units) in active clusters, and thus stored in memory, was used as an indicator of the amount of memory required to run the approach. To evaluate clustering quality, we used external and internal CVIs \cite{Arbelaitz2013}. These indices were calculated using groups of reposts from both active and inactive clusters, but constrained groups were not included in the calculations because they were forcibly assigned to their clusters.

\paragraph*{External CVIs :}

When experimenting on the annotated Riot dataset, the clustering obtained could be compared to the manual partition using external CVIs. Based on pairs of relevant unconstrained groups, we calculated precision, recall and F\textsubscript{0.25}-score, whose definitions according to \cite{Manning2008} are given in Appendix \ref{app:eCVI}. We aimed for a good precision-recall trade-off giving more importance to precision because placing groups that do not belong together into the same cluster is a worse mistake in typical applications than not placing into the same cluster groups that should be together.

\paragraph*{Internal CVIs :}

For all datasets, we examined cluster compactness and separation with internal CVIs. Four internal CVIs were evaluated in preliminary experiments : the average silhouette index \cite{Rousseeuw1987}, a modified version of the Davies-Bouldin (DB) index \cite{Davies1979, Kim2005}, a generalized Calinski-Harabasz index \cite{Calinski1974} and a generalized Dunn index \cite{Dunn1974, Bezdek1998} (details and definitions are given in Appendix \ref{app:iCVI}). However, the Calinski-Harabasz and Dunn indices were ruled out prior to the main experimental phase, primarily due to discrepancies with external CVIs (see Appendix \ref{app:prelim_phase}). Also, the Davies-Bouldin index was exploited in the development of a hyperparameter tuning strategy, but it was deemed too erratic to allow for comparisons between configurations. Ultimately, the only internal CVI used to assess the effects of the factors was the average silhouette index, which exhibited stable behavior across all datasets.

\subsection{Phases in Factorial Experiments}\label{sec:phases}

Experiments were carried out in consecutive phases during which we tested treatments, i.e. combinations of factor levels representing specific CoDyClust configurations.

\subsubsection*{Preliminary Phase}

The goal of the preliminary phase was to assist in the development of hyperparameter tuning strategies and to investigate potential internal CVIs. To shorten this paper, explanations and results for that phase are only presented in Appendix \ref{app:experiments}.

\subsubsection*{Main Phase}

In the main experimental phase, we aimed to understand the effects of experimental factors and to identify treatments leading to valid clusters while remaining sufficiently fast and memory-efficient. This phase was divided into the following two subphases.

\paragraph*{Factorial Experiments:}

First, among the 288 possible treatments ($2 \!\times\! 3 \!\times\! 2 \!\times\! 3 \!\times\! 4  \!\times\! 2$) from Table \ref{tab:factors}, we tested 32 treatments from a $2^{6-1}$ fractional factorial design \cite{Montgomery2019} suitably covering the treatment space. This screening step allowed us to identify non-significant interactions between factors. Then, the full factorial design was simplified based on these interactions that could be ignored, reducing it to 72 treatments to be tested (details in Appendix \ref{app:experiments}). This way, we reduced the amount of computations to perform without sacrificing the quality of the results. Each of these 72 treatments was applied twice, once per hyperparameter strategy developed during the preliminary phase, to each of the four datasets. External CVIs (for the Riot dataset only), internal CVIs and computational efficiency statistics were calculated to measure performances. Based on these experiments, we were able to recommend a value for all configurable features of CoDyClust, with the exception of factor F2.

\paragraph*{Baseline Comparison and Segment Size Investigation:}\label{sec:baseline}

We wanted to further study factor F2, the size of subsequent segments, to better understand its effect on cluster validity, but above all to verify whether batch-incremental processing was beneficial compared to instance-incremental processing. As a special case, CoDyClust performs instance-incremental clustering when it is configured to use subsequent segments of size 1. Therefore, this configuration is a variant of the leader-follower algorithm, a commonly used method for dynamic micropost clustering \cite{Sankaranarayanan2009, Petrovic2010, Phuvipadawat2010, Becker2011, Kumar2015, Unankard2015, Wang2015, Comito2019, Hasan2019}, and we used it as a baseline for comparison. In addition to this baseline segment size of 1 and the sizes already studied (50, 500 and 1000), we also tested segments of size 10, 25, 100 and 250 in order to be able to recommend a value for factor F2. Before conducting this additional series of experiments, all other factors, as well as the hyperparameter tuning strategy, were set to the values recommended following the factorial experiments. 

\subsubsection*{Supplementary Phase}

To validate the results of preceding experimental phases, we conducted a supplementary phase that compared incremental and full-batch clustering. Explanations and results, which are consistent with the results obtained in the main experimental phase, are only presented in Appendix \ref{app:experiments}.

\subsection{Method for Analyzing Results}\label{sec:metho_res}

Results by response variable were analyzed separately for each dataset due to variance heterogeneity across datasets. In doing so, we avoided any challenge related to the fact that factor F6 could not be fully tested for the two smallest datasets. Robust and nonparametric statistical methods were used because of extreme values observed for several response variables, and because the residuals from most preliminary ANOVA models did not appear to be normally distributed. To test interactions between factors, we fitted ANOVA models on rank-based inverse normal transformed values \cite{Blom1958}. Then, we evaluated factor effects with Kruskal-Wallis tests per factor, or for a factor conditional on another one in case of a significant double interaction. Median values per factor levels are presented to show the extent of the effects.


\section{Results and Interpretations}\label{sec:results}

In this section, we report and discuss results from the main experimental phase and make recommendations about CoDyClust's configurations.

\subsection{Selection of a Hyperparameter Tuning Strategy}\label{sec:res:hts}

\begin{figure}[!hbtp]
	\centering
	\includegraphics[width=0.6\linewidth]{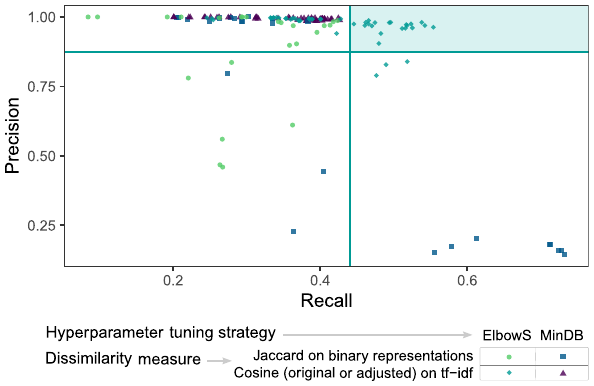}
	\caption{Relation between precision and recall, for the annotated Riot dataset, per hyperparameter tuning strategy and dissimilarity measure. Data points come from the 72 treatments tested in the simplified factorial experiment and the region highlighted in green contains the best treatments according to the precision-recall trade-off.}
	\label{fig:precisionrecall}
\end{figure}

\begin{figure*}[!hbtp]
	\centering
	\includegraphics[width=0.95\linewidth]{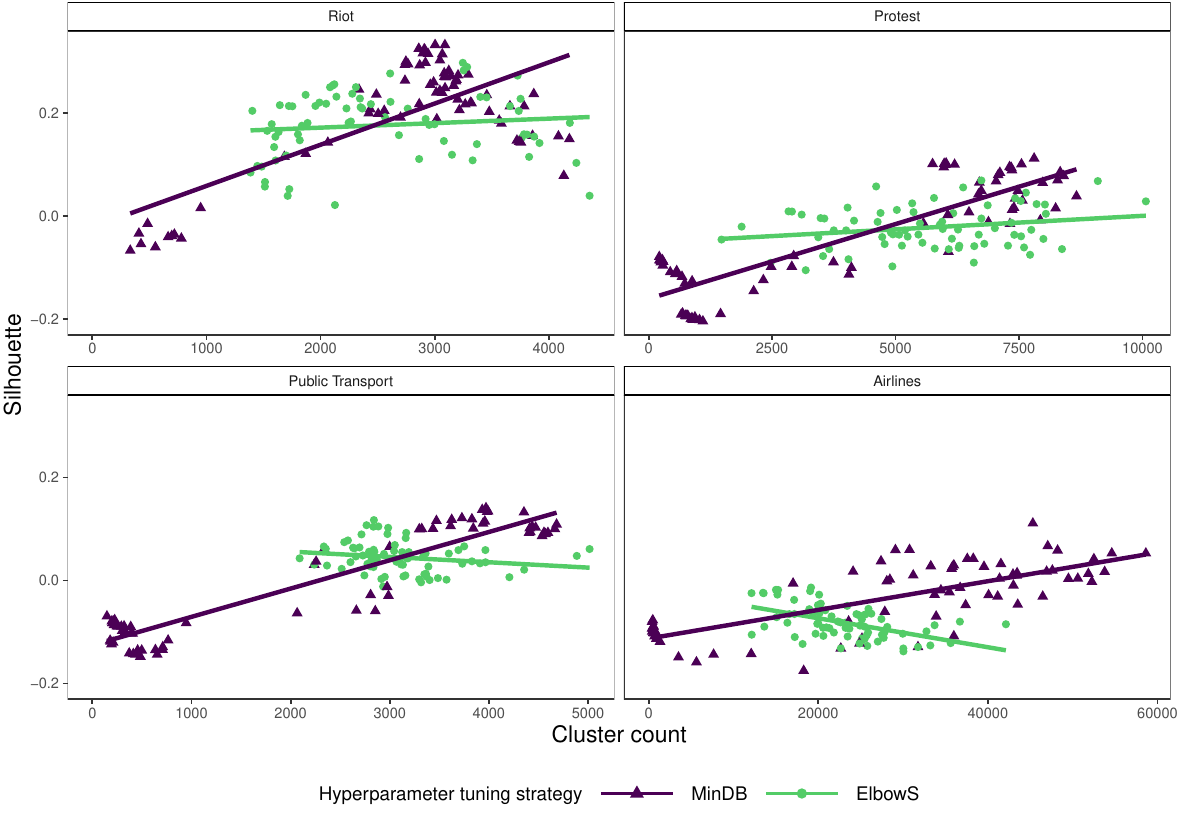}
	\caption{Relation between the silhouette index and the number of clusters formed at the end of a stream processing per dataset and hyperparameter tuning strategy. Data points come from the 72 treatments tested in the simplified factorial experiment and lines are the result of fitting a linear regression.}
	\label{fig:silhouettecc}
\end{figure*}

Two hyperparameter tuning strategies, called \textit{ElbowS} and \textit{MinDB}, emerged from the preliminary experimental phase (details in Appendix \ref{app:prelim_phase}). However, a simple exploration of the factorial experiment results led us to discard the MinDB strategy right away because it never reached simultaneously a good precision and an acceptable recall for the Riot dataset. Indeed, we can see in Figure \ref{fig:precisionrecall} that none of the points obtained using MinDB fall within the region of the best trade-off between precision and recall. Moreover, when considering only results obtained with MinDB, the silhouette index is positively associated with the cluster count for all datasets. This result stands out due to the wide range of cluster counts obtained with MinDB, including some cluster counts near one, as shown in Figure \ref{fig:silhouettecc}. With ElbowS, the cluster count is less scattered, which eliminates the association between the silhouette and cluster count. We recommend using the ElbowS hyperparameter tuning strategy, and only the results obtained with this strategy are analyzed in the following.

Regarding the ElbowS strategy, its basic principle is to select the continuous hyperparameter value where we detect the steepest downward slope in the median silhouette curve (implementation details in Appendix \ref{app:HTS}). Although it may seem counterintuitive not to maximize the silhouette index here, empirical evidence shows that the point where the silhouette curve drops most sharply (the elbow) tends to be located near the peak in the F\textsubscript{0.25}-score curve for the Riot dataset, whereas the maximum in the silhouette curve lies well below the F\textsubscript{0.25}-score peak (see Appendix \ref{app:prelim_phase}), where the level of aggregation is not high enough to achieve an acceptable recall.

\subsection{Factorial Experiments}\label{sec:res_fac}

From the 72 treatments tested during the simplified factorial design with the ElbowS hyperparameter tuning strategy, we obtained the median response values presented in Table \ref{tab:med_fact}. It should be noted that the median silhouette values in the table were shifted by subtracting the minimum observed value of the index for each dataset, making them all positive and easier to compare. As shown in Figure \ref{fig:silhouettecc}, the silhouette values obtained are not very high: when using ElbowS, they do not exceed 0.30 for Riot, 0.07 for Protest, 0.12 for Public Transport, and -0.01 for Airlines. Reassuringly, the silhouette values obtained with incremental clustering are concordant with the values obtained with full-batch clustering (see Appendix \ref{app:supp_phase}). The higher silhouette values for Riot indicate that this dataset is more structured than the others, which is not surprising since it was chosen for annotation because it covers many real-life events.

\begin{sidewaystable}[!htbp]
	\centering \footnotesize
	\begin{threeparttable}
		\captionsetup{width=\textwidth}
		\caption{Median values\tnote{a} of precision, recall, F\textsubscript{0.25}-score, silhouette index\tnote{b} and runtime\tnote{c} from the factorial experiments with the ElbowS hyperparameter tuning strategy.}
		\label{tab:med_fact}
		\begin{tabular}{ll|c|cccc|c|c|c|c|ccc|ccc}
			\toprule
			& & \multicolumn{7}{c|}{\textbf{Riot}} & \textbf{Protest} & \textbf{PT}\tnote{d} & \multicolumn{6}{c}{\textbf{Airlines}} \\
			\textbf{Factor} & \textbf{Level} & \textbf{Prc}\tnote{d} & \multicolumn{3}{c}{\textbf{Recall}} & & \textbf{F\textsubscript{0.25}}\tnote{d} & \textbf{Silh}\tnote{d} & \textbf{Silh}\tnote{d} & \textbf{Silh}\tnote{d} & \multicolumn{3}{c|}{\textbf{Silhouette}} & \multicolumn{3}{c}{\textbf{Runtime}} \\
			\toprule
			\textbf{F1} & \textbf{\texttt{a}} \ same size as others & 
			0.982 & & 0.400 & & & 0.896 & 0.159 & 0.073 & 0.050 & & 0.047 & & & 2.56 & \\
			First seg.& \textbf{\texttt{b}} \ large (3k posts) & 
			0.984 & & 0.370 & & & 0.899	& 0.161 & 0.086 & 0.064 & & 0.053 & & & 2.46 & \\
			\midrule
			& & & \textbf{F5:\texttt{a}} & \textbf{F5:\texttt{b}} & \textbf{F5:\texttt{c}} & \textbf{F5:\texttt{d}} & & & & & & & & \textbf{F4:\texttt{a}} & \textbf{F4:\texttt{b}} & \textbf{F4:\texttt{c}} \\
			\textbf{F2} & \textbf{\texttt{a}} \ 50 posts & 
			\textit{0.968} & \underline{0.489} & \underline{0.497} & 0.369 & 0.369 & 0.903 & 0.161 & 0.077 & 0.055 & & 0.057 & & \textit{11.67} & \textit{10.38} & \textit{11.46} \\
			Other & \texttt{\textbf{b}} \ 500 posts & 
			0.977 & 0.342 & 0.437 & 0.484 & 0.489 & 0.898 & 0.131 & 0.091 & 0.051 & & 0.047 & &  1.95 & 2.56 & 2.50 \\
			seg. & \texttt{\textbf{c}} \ 1k posts &	
			\underline{0.992} & \textit{0.258} & \textit{0.364} & 0.380 & 0.372 & 0.893 & 0.185 & 0.078 & 0.060 & & 0.049 & & \underline{\textbf{1.65}} & \underline{\textbf{2.20}} & \underline{\textbf{2.18}} \\
			\midrule
			\textbf{F3} & \textbf{\texttt{a}} \ disregarded in repres. & 
			0.985 & & 0.387 & & & 0.899 & 0.165 & \underline{0.091} & 0.057 & & 0.054 & & & 2.44 & \\
			C-groups\tnote{d} & \textbf{\texttt{b}} \ considered in repres. & 
			0.980 & & 0.371 & & & 0.892 & 0.159 & \textit{0.067} & 0.048 & & 0.049 & & & 2.62 & \\
			\midrule
			& & & \textbf{F2:\texttt{a}} & \textbf{F2:\texttt{b}} & \textbf{F2:\texttt{c}} & & & & & & & & & & & \\
			\textbf{F4} & \textbf{\texttt{a}} \ Jaccard on 0/1 & 
			0.975 & \textit{0.273} & \textit{0.315} & 0.321 & & \textit{0.844} & \textit{0.095} & 0.071 & 0.048 & \multicolumn{3}{c|}{see \textbf{F5}} & \multicolumn{3}{c}{see \textbf{F2}} \\
			Dissim. & \textbf{\texttt{b}} \ cosine on tf-idf & 
			0.986 & 0.475 & \underline{0.472} & 0.367 & & 0.906 & \underline{\textbf{0.192}} & \underline{0.109} & 0.067 & & & & & & \\
			measure & \textbf{\texttt{c}} \ adj. cosine on tf-idf & 
			0.983 & \underline{0.478} & 0.468 & 0.369 & & \underline{\textbf{0.910}} & 0.185 & \textit{0.063} & 0.055 & & & & & & \\ 
			\midrule
			& & & & & & & & & & & \textbf{F4:\texttt{a}} & \textbf{F4:\texttt{b}} & \textbf{F4:\texttt{c}} & & & \\
			\textbf{F5} & \textbf{\texttt{a}} \ complete linkage HAC & 
			0.990 & \multicolumn{3}{c}{see \textbf{F2}} & & 0.889 & \underline{\textbf{0.196}} & 0.082 & \underline{\textbf{0.077}} & 0.050 & \underline{\textbf{0.115}} & \underline{\textbf{0.072}} & & 2.74 & \\
			Clust. & \textbf{\texttt{b}} \ WPGMA HAC & 
			0.973 & & & & & 0.907 & 0.160 & 0.083 & 0.070 & 0.052 & 0.105 & 0.072 & & 2.70 & \\
			method & \textbf{\texttt{c}} \ single linkage HAC & 
			0.983 & & & & & 0.899 & 0.163 & \underline{0.105} & 0.049 & 0.043 & 0.064 & 0.026 & & 2.35 & \\
			& \textbf{\texttt{d}} \ DBSCAN &
			0.983 & & & & & 0.884 & \textit{0.108} & \textit{0.050} & \textit{0.019} & 0.044 & \textit{0.033} & \textit{0.007} & & 2.35 & \\ 
			\midrule
			\textbf{F6} & \textbf{\texttt{a}} \ late detection & 
			0.987 & & 0.387 & & & 0.899 & \underline{0.192}\tnote{e} & 0.088 & -\tnote{f} & & 0.056 & & & \textit{2.89} & \\
			Inactivity & \textbf{\texttt{b}} \ early detection & 
			0.980 & & 0.371 & & & 0.896 & \textit{0.137} & 0.069 & - & & 0.045 & & & \underline{\textbf{2.10}} & \\
			\bottomrule
		\end{tabular}
		\begin{tablenotes}
			\scriptsize
			\item [a] A value underlined for a factor within a column means that the factor effect for the response variable measured on the given dataset is significant according to a Kruskal-Wallis test at the 5\% significance level. A p-value below 0.001 is indicated by an underlined value printed in bold. When a double interaction was significant between two factors, the factor with the strongest effect was identified and the effect for that factor was tested while conditioning on the other factor involved in the interaction (leading to a sub-column per level of the conditioning factor, identified in subtitle). The value underlined is the best one (smallest for the runtime, largest for all other variables) and the one in italics the worst one, but these could be statistically equivalent to other values in the sub-column.
			\item [b] Let $silh$ be the silhouette index values obtained at the end of the stream processing. The silhouette values presented here are $silh - \min{(silh)}$, where $ \min{(silh)}$ is the minimum value of $silh$ obtained for a treatment on the given dataset.
			\item [c] Runtimes are computational times (in minutes) to process 5k posts at the end of the Airlines stream.
			\item [d] PT = Public Transport, Prc = Precision, F\textsubscript{0.25} = F\textsubscript{0.25}-score, Silh = Silhouette index, C-groups = Constrained groups.
			\item [e] For the Riot dataset, level \texttt{a} of factor F6 is defined as ``no inactivity detection'' instead of ``late inactivity detection''.
			\item [f] For the Public Transport dataset, the effect of factor F6 could not be evaluated because the dataset is too small (see Section \ref{sec:datasets}).
		\end{tablenotes}
	\end{threeparttable}
\end{sidewaystable}

\subsubsection{Cluster validity}

We first examine the effects of experimental factors on the external and internal CVIs in Table \ref{tab:med_fact}. For factor F1, the size of the first segment, we detected no significant effect, on any of the CVIs and datasets. We perceived a weak, but significant, effect for factors F3 and F6 on the silhouette index. For all datasets, the median silhouette value is higher when constrained groups are not taken into account in the representations of units, and this effect of factor F3 was significant for the Protest dataset. Similarly, median silhouette values are higher for late inactivity detection for all datasets, and this effect of factor F6 was significant for the Riot dataset (for which, in fact, late detection means no inactivity detection, see Section \ref{sec:datasets}). 

The size of subsequent segments, factor F2, exhibited significant but opposite effects on the precision and the recall for the Riot dataset, leading to no significant effect detected for the F\textsubscript{0.25}-score. The best precision was obtained with segments of size 1k posts, but the best recall was obtained, when using complete linkage or WPGMA HAC as clustering method, with segments of size 50 posts. The results from the baseline comparison experiments will help us better understand the effect of this factor (see Section \ref{sec:res_baseline}).

We did not detect a significant effect of factor F5, the clustering method, on external cluster validity, but it impacted strongly internal cluster validity. The effect of F5 on the silhouette index is significant for all datasets, with DBSCAN obtaining lower median silhouette values than other methods. Poor performances when clustering microposts with DBSCAN were also obtained in other studies \cite{Ibrahim2018} and \cite{Curiskis2020}. The method that most often got the highest median silhouette values is complete linkage HAC.

Finally, the most pronounced effect was observed for factors F4, the dissimilarity measure, which had a significant impact on the recall, the F\textsubscript{0.25}-score and the silhouette index for the Riot dataset, as well as on the silhouette index for the Protest and Airlines datasets. Whatever the CVI, the Jaccard dissimilarity on binary representations clearly does not perform as well as the cosine dissimilarity on tf-idf representations. We can see this result in Table \ref{tab:med_fact}, but also in Figure \ref{fig:precisionrecall}, where no point within the region of best precision-recall trade-off was obtained using the Jaccard dissimilarity. Also, the adjusted cosine dissimilarity on tf-idf exhibits results either similar or worse (e.g. for the silhouette index on the Protest dataset) than results from the original cosine dissimilarity on tf-idf.

\subsubsection{Computational Time and Memory Use}

We used Airlines, our largest dataset containing about 172k posts, to evaluate CoDyClust's capacity to process microblog streams in near-real-time on finite computer memory\footnote{Experiments were conducted in 2020 on servers equipped with a 2 x Intel Gold 6148 Skylake @ 2.4 GHz CPU and between 92 to 752 GB of RAM. On more recent and powerful machines, runtimes would be lower.}. Table \ref{tab:med_fact} presents runtimes per factor levels to process 5k posts at the end of the Airlines stream. Due to the way CoDyClust is implemented, the smaller the segments, the slower the computation, even more so when the Jaccard dissimilarity is used. Late inactivity detection also slows down computation, but to a lesser extent. However, even the slowest treatment would allow near-real-time clustering since the latter needs around 20 minutes to process 5k posts, whereas this number of instances takes on average 292 minutes to arrive in the Airlines stream. Note that, as expected, disregarding constrained groups in representations speeds up the calculations, but not to a degree that could be detected as significant.

\begin{figure}[!hbtp]
	\centering
	\includegraphics[width=\linewidth]{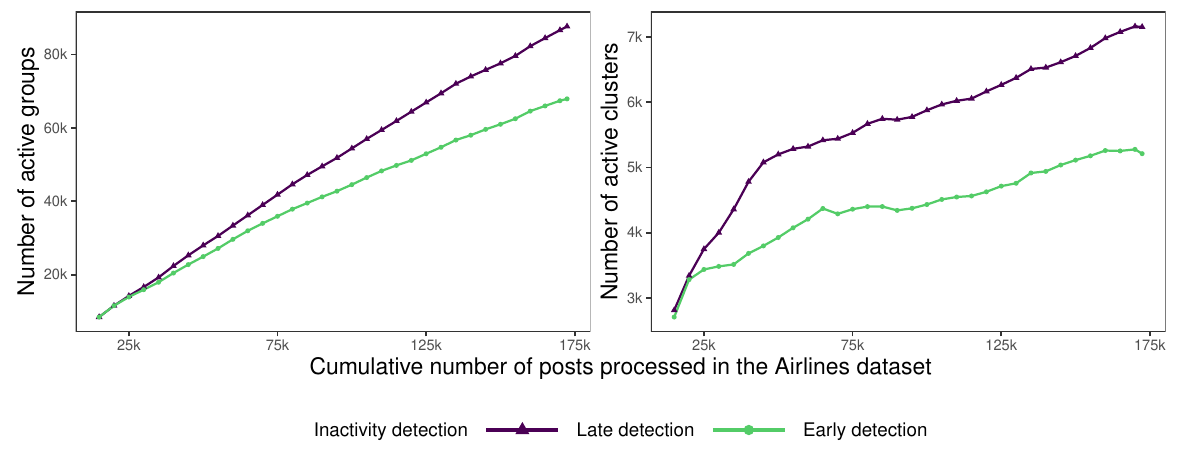}
	\caption{Evolution of the active group and cluster counts across the Airlines stream. Points are median counts (over factors F1, F2 and F3) according to inactivity detection (factor F6), conditional on using the cosine dissimilarity on tf-idf representations, complete linkage HAC and tuning strategy ElbowS.}
	\label{fig:count}
\end{figure}

Memory use was investigated with the number of active groups, whose evolution during the processing of the Airlines stream is showed in Figure \ref{fig:count}, along with the number of active clusters. We observe a decrease in the group count by detecting inactivity earlier, which confirms that factor F6 indeed allows the management of the data volume. However, clusters would need to be archived even earlier, with inactivity detection thresholds stricter than those tested in experiments, in order to keep the group count bounded, which should prevent the number of clusters from maintaining an overall upward trend. 

\subsubsection{Recommendations}\label{sec:recommend}

Based on practical considerations and experimental results analyzed so far, we recommend the following configuration for CoDyClust.

\begin{description}
	\item[Hyperparameter tuning strategy] ElbowS is preferable since it performs well in terms of external cluster validity and it provides more robust and stable results than MinDB.
	\item[Factor F1] Since the size of the first segment showed no effect on any of the responses, we suggest using the same size for every segment, which simplifies the configuration.
	\item[Factor F2] The recall index favors segments of size 50, but internal CVIs are not significantly affected by the size of subsequent segments. Also, as expected, the smaller the segments, the slower the processing. The effect of this factor is further studied in Section \ref{sec:res_baseline}. 
	\item[Factor F3] Disregarding constrained groups in the representations of units might give a slightly better internal cluster validity and makes the document-term matrix sparser, so we recommend it.
	\item[Factor F4] Given that the Jaccard dissimilarity on binary representations sometimes performed very poorly, and the adjusted cosine dissimilarity never outperformed the original cosine, the recommended level for factor F5 is the cosine dissimilarity on tf-idf representations.
	\item[Factor F5] We recommend using complete linkage HAC because results on the silhouette index provide evidence in favor of that clustering method. But above all, we advise against using DBSCAN.
	\item[Factor F6] Early inactivity detection reduces the volume of active data and makes processing faster. Moreover, we did not detect an effect of inactivity detection on external cluster validity. However, early detection tends to reduce internal cluster validity, but only to a minimal extent, which is a very small price to pay for computational efficiency. Therefore, we recommend using early inactivity detection.
\end{description}

\subsection{Baseline Comparison and Segment Size Investigation}\label{sec:res_baseline}

After setting all factors, except F2, to their recommended values, we tested more sizes for subsequent segments, among which size 1 acts as a baseline that reproduces the leader-follower algorithm \cite{Duda2000}. CoDyClust configured to operate instance-incrementally and to use the cosine dissimilarity on tf-idf representations is similar to the benchmark approach for micropost clustering proposed by Becker et al. \cite{Becker2011}. Our results indicate that single-post segments are never the best option. Table \ref{tab:segsize} shows that this baseline setting did not reach external and internal CVI values as high as other segment sizes, for any dataset. And, of course, the algorithm is very slow with segments of size 1 since it was designed to operate batch-incrementally. So batch-incremental clustering with CoDyClust outperforms instance-incremental clustering.

\begin{table}[!hbtp]
	\centering\scriptsize
	\begin{threeparttable}
		\caption{Comparison with baseline\textsuperscript{\dag} and segment size effect on precision, recall, F\textsubscript{0.25}-score, silhouette index and runtime}
		\label{tab:segsize}
		\begin{tabular}{r|rrrrrr|rr|rr|rrr}
			\toprule
			\textbf{Seg} & \multicolumn{6}{c|}{\textbf{Riot}} & \multicolumn{2}{c|}{\textbf{Protest}} & \multicolumn{2}{c|}{\textbf{PT}\tnote{a}} & \multicolumn{3}{c}{\textbf{Airlines}} \\
			\textbf{Size} & \textbf{CCa}\tnote{b} & \textbf{Prc}\tnote{a} & \textbf{Rcl}\tnote{a} & \textbf{F\textsubscript{0.25}}\tnote{a} & \textbf{Silh}\tnote{a} & \textbf{CC}\tnote{b} & \textbf{Silh}\tnote{a} & \textbf{CC}\tnote{b} & \textbf{Silh}\tnote{a} & \textbf{CC}\tnote{b} & \textbf{Silh}\tnote{a} & \textbf{CC}\tnote{b} & \textbf{Time}\tnote{c} \\
			\midrule
			\textsuperscript{\dag}1 & 204 & 0.967 & 0.492 & 0.915 & 0.193 & 2024 & 0.038 & 5631 & 0.079 & 2547 & -0.034 & 17 783 & 470.00 \\
			\specialrule{0.4pt}{1pt}{2pt}
			10 & 201 & 0.966 & 0.508 & 0.918 & 0.177 & 1994 & 0.036 & 5430 & 0.065 & 2368 & -0.046 & 18 096 & 42.60 \\
			25 & 217 & 0.997 & \textbf{0.536} & \textbf{0.949} & 0.205 & 2161 & 0.034 & 5481 & 0.076 & 2561 & -0.056 & 13 898 & 17.89 \\
			50 & 196 & 0.980 & \textbf{0.550} & \textbf{0.937} & 0.191 & 1894 & 0.029 & 5498 & 0.065 & 2381 & -0.057 & 16 181 & 10.07 \\
			100 & 192 & 0.936 & 0.448 & 0.879 & 0.169 & 1779 & 0.033 & 5500 & 0.085 & 2660 & -0.055 & 14 050 & 5.81 \\
			250 & 229 & 0.992 & 0.403 & 0.913 & 0.229 & 2314 & 0.039 & 5549 & 0.092 & 2596 & -0.057 & 14 266 & 3.29 \\
			500 & 243 & 0.997 & 0.344 & 0.897 & 0.229 & 2345 & 0.017 & 4369 & 0.105 & 2885 & -0.021 & 19 039 & 2.51 \\
			1000 & 254 & 0.996 & 0.303 & 0.878 & 0.238 & 2152 & 0.071 & 6364 & 0.115 & 2828 & -0.052 & 12 657 & 1.88 \\
			\bottomrule
		\end{tabular}
		\begin{tablenotes}
			\scriptsize
			\item [a] PT = Public Transport, Prc = Precision, Rcl = Recall, F\textsubscript{0.25} = F\textsubscript{0.25}-score, Silh = Silhouette index.
			\item [b] CCa = Cluster count considering only the annotated part of the Riot dataset, restricted to relevant labels; CC = Cluster count (number of clusters in the last partition obtained, the one for which the silhouette index was calculated).
			\item [c] Time = computational time (in minutes) to process 5k posts at the end of the Airlines stream.
		\end{tablenotes}
	\end{threeparttable}
\end{table}

Variations observed in CVI values across segment sizes in Table \ref{tab:segsize} are not very large. The largest difference is 0.247 and was obtained for the recall, with the highest recall, for size 50, of 0.550, and the lowest recall, for size 1000, of 0.303. The relationship between the segment size and the recall seems to be quadratic, with a positive association between sizes 1 and around 45, and a negative one afterwards. However, differences across segment sizes for the precision and the silhouette index are not large enough to grant them significance, and these indices appear to be more closely associated with the cluster counts than with the segment size. In the end, segments of size 25 and 50 are the ones getting the best F\textsubscript{0.25}-scores (0.949 and 0.937, respectively). These results are consistent with the literature, since  fragmentation is known to be common in instance-incremental clustering \cite{Farzindar2015}, and Repp and Ramampiaro \cite{Repp2018} also obtained better external cluster validity with short but non-unitary segments.

Therefore, from a clustering quality point of view, we recommend a segment size between 20 and 70. The choice of a specific value within that range should take into account the fact that as the segment size decreases, cluster updates become more frequent, but CoDyClust processing time increases. The user ought to make sure that near-real-time processing is still possible for the chosen segment size with the available computing resources.

\subsection{Example of Micropost Partition}\label{sec:ex_partition}

\begin{figure}[!hbtp]
	\centering
	\includegraphics[width=\linewidth]{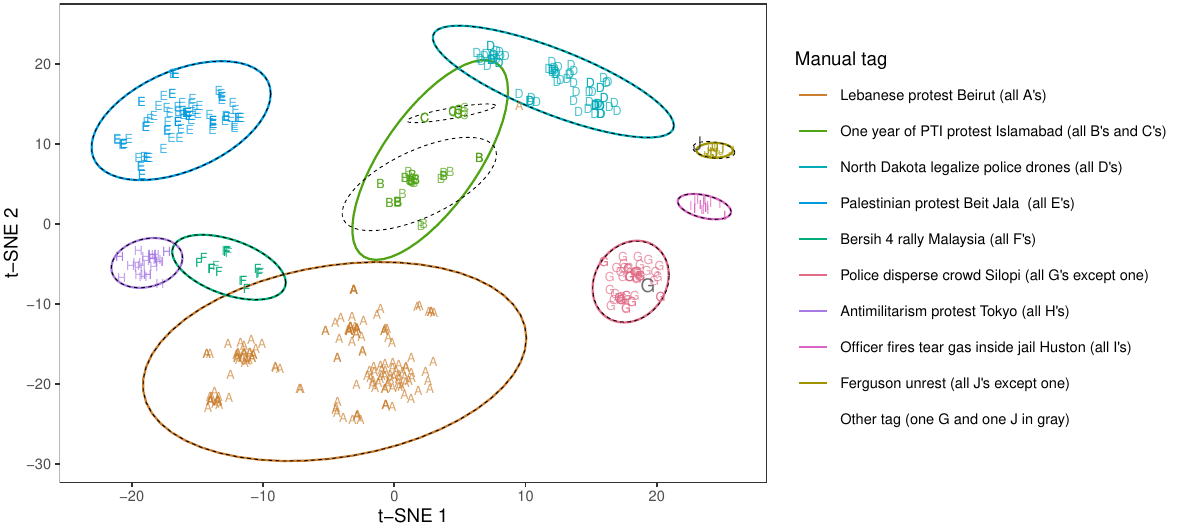}
	\caption{2D representation with t-SNE of the annotated groups assigned to one of the ten largest automatic clusters obtained by processing the Riot stream with CoDyClust configured as recommended and using segments of size 25. Letters and dotted-line ellipses identify automatic clusters whereas colors and full-line ellipses identify manual tags.}
	\label{fig:tsnep}
\end{figure}

Using t-distributed Stochastic Neighbor Embedding (t-SNE) \cite{Van2008}, we obtained and plotted in Figure \ref{fig:tsnep} 2D coordinates for the annotated groups classified in the ten largest clusters returned by CoDyClust when processing the Riot dataset with the recommended configuration and segments of size 25 (see Appendix \ref{app:recomm_config} for details). The manual tags obtained from annotating this dataset typically refer to protest-related events that took place in various locations around the world on August 30, 2015. In Figure \ref{fig:tsnep}, all but two of the illustrated groups are automatically clustered only with other groups having the same manual tag. Given the excellent precision that CoDyClust can achieve, users of a social media monitoring platform relying on CoDyClust could be confident that the clusters displayed contain posts about the same topic.

\section{Conclusion}

To tackle the challenges of partitioning streaming microposts by topic in order to support social media monitoring, we propose CoDyClust, a constrained and dynamic clustering approach. CoDyClust incrementally partitions incoming textual posts while enforcing must-link constraints to ensure that posts forming conversations are clustered together. To deal with memory and time restrictions while maintaining direct access to posts under active discussion, CoDyClust keeps the clusters most likely to receive new messages in memory, but periodically archives the least active clusters. Other small features of CoDyClust limit the amount of memory used and speed up calculations, namely the handling of reposts as duplicates and the use of global representations for clusters. Since CoDyClust allows clusters to be created and later archived, it adapts to concept drift in the stream. The approach is also designed to cope with noise, as irrelevant posts are common in microblogs. For instance, updating the clusters in batches, rather than reacting to each new post, smooths out noise. Moreover, disregarding constrained groups in representations allows ignoring off-topic reaction posts in dissimilarity calculation. Our experiments show that, when configured as recommended, CoDyClust can produce a partition reaching a better external cluster validity than a partition obtained with an instance-incremental baseline approach.

Even if CoDyClust is intended to process microposts, it could easily be adapted to solve other dynamic clustering problems. For example, it could be used to cluster streaming news, traveler reviews, insurance claims, or images and videos posted online. CoDyClust could also be tailored to perform dynamic customer or patient segmentation. The approach is general enough to handle data instances described by any text representation, or even by variables of arbitrary types, as long as a dissimilarity can be defined between sets of instances. Additionally, the concept of groups to aggregate duplicates is particularly well-suited to social media platforms that allow users to repost messages, but it could be extended to any other type of duplicate. Finally, must-link constraints would be useful in many potential applications, such as the clustering of questions (and their answers) posted on a question-and-answer website, emails (containing replies and forwarded messages), or transactions (with, for example, refunds related to an original purchase). Of course, levels of the aggregation scheme can be omitted if they are not required for a utility. 

In future work, we intend to improve CoDyClust's forgetting mechanism by refining the activity model used to archive clusters with non-homogeneous Poisson processes. A more effective management of in-memory data volume would speed up the algorithm. Also, automatic hyperparameter tuning could be simplified so that it can be performed quickly enough to be repeated during the processing of a data stream, either periodically or as needed when a concept drift affecting hyperparameters is detected. Lastly, although it would increase implementation complexity, integrating into CoDyClust embedding-based data unit representations capable of detecting rephrasing would be worth exploring in order to assess their impact on performance.


\section*{Acknowledgments}

This work was supported by a graduate scholarship from the Natural Sciences and Engineering Research Council of Canada (NSERC) to S. Baillargeon, Mitacs Accelerate internships in partnership with Thales Canada, and NSERC Discovery grants to T. Duchesne and C. Gagn\'e. C. Gagn\'e is also supported by the Canadian Institute for Advanced Research (CIFAR) through a Canada-CIFAR Artificial Intelligence chair associated with Mila. The authors used computational facilities offered by Calcul Qu\'ebec.  

\section*{Code Availability}

An implementation of CoDyClust is publicly available at \url{https://github.com/sophieb/CoDyClust} under the MIT license.



\bibliography{CoDyClust}

\newpage

\appendix

\section*{Supplemental Material}\label{app:intro}

\titleformat{\section}{\normalfont\Large\bfseries}{Appendix \thesection}{1em}{}

\makeatletter
\renewcommand{\thefigure}{S\@arabic\c@figure}
\renewcommand{\thetable}{S\@arabic\c@table}
\makeatother

\bigskip

\section{Supplement About Related Work}\label{app:relatedwork}

To facilitate comparison between CoDyClust and related work, we have summarized in Table \ref{tab:survey} the points discussed in Section \ref{sec:relatedWork}. And to complete the comparison, we cover a few additional points regarding the calculation of dissimilarities over representations of posts or clusters.\\

It should be noted that our literature review is not exhaustive since this is not a survey paper. The related work covered here includes pioneering work as well as a variety of methods selected to provide an overview of the diversity of the numerous approaches proposed for the clustering of short texts from a social network. Our literature review aimed to identify clustering methods that were both incremental and constrained, in order to ensure that messages forming conversations would be grouped together. However, we have not found any existing micropost clustering method that possesses both of these characteristics, hence the development of CoDyClust to address this research gap. 

\subparagraph*{Representations of Posts:} Posts are characterized from their text messages in the papers listed in Table \ref{tab:survey}, using common Natural Language Processing (NLP) techniques \cite{Jurafsky2009}. Most approaches represent a post by a vector of tf-idf weights. Many use unadjusted tf-idf weights \cite{Ibrahim2018, Curiskis2020, Knittel2022, Sankaranarayanan2009, Petrovic2010, Aggarwal2012, Unankard2015, Wang2015, Hasan2019, Fei2023}, as CoDyClust currently does; others boost the weights of hashtags \cite{Petkos2014, Phuvipadawat2010, Becker2011}; named entities \cite{Petkos2014, Phuvipadawat2010} and user mentions \cite{Phuvipadawat2010}. More simply, some approaches rely on term frequencies \cite{Unankard2015, Comito2019, Di2021} or binary presence indicators \cite{Ifrim2014} (which CoDyClust can also do). Terms are sometimes defined \cite{Ifrim2014} or extended \cite{Comito2019} with n-grams. Some dissimilarities require only a raw string as representation for a post \cite{Arin2018, Kumar2015}. In more recent work \cite{Curiskis2020, Cao2024, Repp2018, Fei2023}, posts representations are sometimes obtained using text embedding techniques based on neural networks, such as word2vec \cite{Mikolov2013}, GloVe \cite{Pennington2014} or Sentence-BERT \cite{Reimers2019}.

\subparagraph*{Representations of Clusters:} Some authors avoid defining global representations for clusters by conducting only post-to-post comparisons \cite{Ifrim2014, Petkos2014, Arin2018, Cao2024, Petrovic2010, Kumar2015, Repp2018, Fei2023}. Others define cluster centroids as averages of their post representations \cite{Ibrahim2018, Curiskis2020, Becker2011, Unankard2015, Wang2015, Hasan2019}. In the remaining approaches, including CoDyClust, the clusters are seen as large documents in which the texts of their posts are pooled together, then a global representation is derived \cite{Knittel2022, Sankaranarayanan2009, Phuvipadawat2010, Aggarwal2012, Comito2019, Di2021}.

\subparagraph*{Similarity or Dissimilarity:} Many researchers cited in Table \ref{tab:survey} compare units using the cosine dissimilarity on vector representations \cite{Ifrim2014, Petkos2014, Ibrahim2018, Knittel2022, Cao2024, Sankaranarayanan2009, Petrovic2010, Becker2011, Unankard2015, Wang2015, Repp2018, Hasan2019, Di2021}. The Euclidean \cite{Ibrahim2018, Curiskis2020, Unankard2015}, Jaccard \cite{Unankard2015} or Manhattan \cite{Unankard2015} distances have also been employed. Customized similarities have been proposed \cite{Comito2019, Phuvipadawat2010}; including combinations of the cosine similarity on tf-idf with a similarity measuring the strength of the connections between authors \cite{Aggarwal2012} or with similarities based on word co-occurrence and semantics \cite{Fei2023}. Researchers using raw string representations use the compression distance \cite{Kumar2015} or the longest common substring similarity \cite{Arin2018}. Some form of time decay is sometimes added to the measure \cite{Sankaranarayanan2009, Comito2019}. CoDyClust was tested with the Jaccard distance, the cosine dissimilarity, and a modified version of the cosine dissimilarity, inspired by Sankaranarayanan et al. \cite{Sankaranarayanan2009}, in which the dissimilarity is fixed to 1 when units compared have only one term in common.

\begin{sidewaystable}[!htbp]
	\centering\small
	\begin{threeparttable}
		\caption{Comparison of CoDyClust with Related Work on Partitional Clustering of Microposts}
		\label{tab:survey}
		\begin{tabular}{L{0.22\textwidth}|L{0.09\textwidth}L{0.21\textwidth}L{0.09\textwidth}L{0.09\textwidth}|L{0.11\textwidth}L{0.04\textwidth}} \toprule
			\textbf{Reference} &  \textbf{Type of Increments} &  \textbf{Unbounded Volume of Incoming Data Solution\tnote{a}} & \textbf{Duplicated Posts Sol.\tnote{b}} & \textbf{Reaction \newline Posts Sol.\tnote{b}} & \textbf{Clustering Method\tnote{c}} & \textbf{AHT\tnote{d}} \\ \midrule
			Ifrim et al. \cite{Ifrim2014} & \textit{none} & - & \textit{no} & \textit{no} & HAC & \textit{no} \\
			Petkos et al. \cite{Petkos2014} & \textit{none} & - & aggregation & constraints & LF & \textit{no} \\
			Ar{\i}n et al. \cite{Arin2018} & \textit{none} & - & \textit{no} & \textit{no} & custom & \textit{no} \\
			Ibrahim et al. \cite{Ibrahim2018} & \textit{none} & - & \textit{no} & \textit{no} & many & \textit{no} \\
			Curiskis et al. \cite{Curiskis2020} & \textit{none} & - & filtered-out & \textit{no} & many & \textit{no}\\ 
			Knittel et al. \cite{Knittel2022} & \textit{none} & - & \textit{no} & \textit{no} & Spher. k-means & \textit{no} \\
			Cao et al. \cite{Cao2024} & \textit{none} & - & \textit{no} & \textit{no} & Graph-based & \textit{no} \\ \midrule
			Sankaranarayanan et al. \cite{Sankaranarayanan2009} & instance & TBR \ (average timestamps)  & \textit{no} & \textit{no} & LF & \textit{no}\\
			Petrovi{\'c} et al. \cite{Petrovic2010} & instance & size limit on post buckets & \textit{no} & \textit{no} & LF & \textit{no} \\
			Phuvipadawat and Murata \cite{Phuvipadawat2010} & instance & \textit{no} & \textit{no} (\#+) & \textit{no} & LF & \textit{no} \\
			Becker et al. \cite{Becker2011} & instance & \textit{no} & \textit{no} (\#+) & \textit{no} (\#+) & LF & \textit{no} \\
			Aggarwal and Subbian \cite{Aggarwal2012} & instance & fixed number of clusters $k$ & \textit{no} & \textit{no} & LF with fixed $k$ & \textit{no} \\
			Kumar et al. \cite{Kumar2015} & instance & TBR \ (Poisson process) & \textit{no} & \textit{no} & LF & \textit{no} \\
			Unankard et al. \cite{Unankard2015} & mini-batch & fixed width time window & \textit{no} & \textit{no} & LF + merging & \textit{no} \\
			Wang et al. \cite{Wang2015} & instance & TBR \ (average timestamps) & \textit{no} & \textit{no} & LF & \textit{no} \\
			Repp and Ramampiaro \cite{Repp2018} & mini-batch & fixed number of original posts & filtered-out & \textit{no} & mini-batch LF & \textit{no} \\
			Comito et al. \cite{Comito2019} & instance & TBR \ (lifespan) & \textit{no} & \textit{no} & LF & \textit{no} \\
			Hasan et al. \cite{Hasan2019} & instance & TBR \  (expiry time) & \textit{no} & \textit{no} & LF + merging & \textit{no} \\
			Di Girolamo et al. \cite{Di2021} & mini-batch & \textit{no} & filtered-out & \textit{no} (\#+) & EGT-based & \textit{no} \\ 
			Fei et al. \cite{Fei2023} & instance & TBR \ (creation time) & \textit{no} & \textit{no} & Onl. DBSCAN & \textit{no} \\ \midrule
			CoDyClust & mini-batch & TBR \ (Poisson process) & aggregation & constraints & configurable & yes \\ \bottomrule
		\end{tabular}
		\begin{tablenotes}
			\footnotesize
			\item [a] TBR = Threshold-Based Rule to remove clusters 
			\item [b] \#+ = counts of reposts, replies or quotes are used in post-processing 
			\item [c] HAC = Hierarchical Agglomerative Clustering, LF = Leader-Follower algorithm, Spher. = Spherical, EGT = Evolutionary Game Theory, Onl. = Online
			\item [d] AHT = Automatic Hyperparameter Tuning
		\end{tablenotes}
	\end{threeparttable}
\end{sidewaystable}

\newpage

\section{Supplements About Methods}\label{app:methods}

\bigskip

\noindent The symbols used in the present appendix are listed in Table \ref{tab:notation}.

\begin{table}[!hbtp]
	\centering\small
	\captionsetup{width=\textwidth}
	\caption{List of Symbols Used}
	\label{tab:notation}
	\vspace*{-6pt}
	\begin{tabular}{p{0.04\columnwidth}p{0.76\columnwidth}}
		\toprule
		$t$ & time point \\
		$\Theta$ & chosen \textbf{configuration} of CoDyClust\\
		$H(t)$ & \textbf{hyperparameter grid} for the search during tuning\\
		\midrule
		\multicolumn{2}{l}{\textbf{Data units} (singletons and agglomerations)}\\
		\midrule
		$d$ & a \textbf{data instance}: single micropost\\
		$g(t)$ & a \textbf{group} of reposts at time $t$: set composed of an original post and all of its reposts published up to time $t$\\
		$b(t)$ & a \textbf{bundle} at time $t$: set of groups at time $t$ constrained to be together\\
		$c(t)$ & a \textbf{cluster} at time $t$: set of similar bundles at time $t$\\
		\toprule
		\multicolumn{2}{l}{\textbf{Latest stream segment} (to process)}\\
		\midrule
		$w$ & most recently completed \textbf{time window}\\
		$s_w$ & stream \textbf{segment} over $w$: $\{ d \ | \ d \text{ was published during } w\}$\\
		$P_w$ & information about the \textbf{processing} of $s_w$ to transfer from one step to another\\
		\toprule
		\multicolumn{2}{l}{$A(t)$ \ \textbf{Active part of the stream} at time $t$, containing the following:}\\
		\midrule
		$G(t)$ & all \textbf{groups} in an active cluster: $\{ g(t) \ | \ g(t) \text{ is active} \}$ \\
		$B(t)$ & all \textbf{bundles} in an active cluster: $\{ b(t) \ | \ b(t) \text{ is active} \}$\\
		$C(t)$ & all active \textbf{clusters}: $\{ c(t) \ | \ c(t) \text{ is active} \}$\\
		$R(t)$ & \textbf{relational table} defining membership of groups to bundles and of bundles to clusters in $A(t)$\\
		$I(t)$ & global \textbf{information} about $A(t)$\\
		$T(t)$ & results from \textbf{hyperparameter tuning} (clusters and relations per search grid node, archived when tuning is done)\\
		\toprule
		\multicolumn{2}{l}{\textbf{Inactive part of the stream}}\\
		\midrule
		$C^\slashed{a}_w$ & \textbf{clusters declared inactive} at the end of the processing of $s_w$\\
		$I^\slashed{a}(t)$ & global \textbf{information} about the inactive part of the stream\\
		\bottomrule
	\end{tabular}
\end{table}
\bigskip

The notation $(t)$ (e.g., $g(t)$) means that the entity evolves over time, whereas the index $w$ (e.g., $s_w$) means that the entity is associated with a time window. However, in the following, the notation $(t)$ is omitted to simplify the presentation.

\newpage

\subsection{Processing}

\medskip

\subsubsection{Algorithmic Description of Processing Steps}\label{app:subalgo}

CoDyClust processes each stream segment following Algorithm \ref{algo:processSegment}. The four subroutines called in this algorithm, namely \textsc{group\_duplicates}, \textsc{apply\_constraints}, \textsc{perform\_clustering}, and\linebreak \textsc{detect\_inactive\_clusters}, are described algorithmically in this section. Here is additional information about these sub-algorithms:
\begin{itemize}
	\item The symbol $\circlearrowright$ serves as a bullet point for an instruction leading to the update of a data structure.
	\item What we call a ``match matrix'' in Algorithm 2.2 (i.e., $M^r$ ) is a binary, square and symmetric matrix with one row and one column per data unit. A value of one in a match matrix indicates that two units match (i.e., are linked) and a value of zero that they do not match. We use the fact that such a matrix is equivalent (if we put zeros on the diagonal) to an adjacency matrix for a finite undirected simple graph containing one node for each data unit to compare and connections between units under must-link constraints. Finding connected components in that graph \cite{Biggs1993} amounts to finding sets of units to merge from the match matrices. We do so using a graph routine for sparse matrices from the Python library SciPy \cite{scipy}. Petkos et al. \cite{Petkos2014} also used graph theory to deal with must-link constraints. 
	\item Still in Algorithm 2.2, bundle merging because of must-link constraints for related groups is rare but possible. For example, a reply (in group $g_c$) to a certain post (in group $g_b$) could contain the URL of another post (in group $g_a$). In such a case, $g_c$ replies to $g_b$ and refers to $g_a$. Therefore, we want $g_c$ to be in the same bundle as both $g_b$ and $g_a$. If these groups were seen in earlier segments and are in separate bundles, these have to be merged. Furthermore, if these separate bundles belonged to distinct clusters, these are forced to merge in Algorithm 2.3.
	\item Algorithm 2.3 contains a call to a subroutine named \textsc{call\_clustering\_function}{}. Basically, this subroutine calls well-known functions from a Python library implementing the dissimilarity-based clustering method to use according to configurations in $\Theta$. For example, if Hierarchical Agglomerative Clustering (HAC) is requested (whatever the chosen linkage), functions from the Python library SciPy \cite{scipy} are called and if DBSCAN is requested, functions from the Python library scikit-learn \cite{scikit-learn} are called.
\end{itemize}

\newpage

\renewcommand{\thealgorithm}{} 

\begin{algorithm}[!htbp]
	\small
	\caption{\textbf{2.1} \ - \ Step 1: \textsc{group\_duplicates}}
	\begin{algorithmic}[1]
		\Require $s_w$, $A$ (elements used: $G$, $I$), $P_w$
		\Ensure updates $G$ and $I$ inside $A$; updates $P_w$
		\ForAll{$\mathit{post} \in s_w$}
		\State $\mathit{group\_ID} \leftarrow$ determine the group ID of $\mathit{post}$ 
		\If{$\mathit{group\_ID}$ is not a member of $G \in A$}
		\State $\circlearrowright A$: initialize empty new group in $G$
		\EndIf
		\State $\circlearrowright A$: add $\mathit{post}$ to its group in $G$, increment post count in $I$
		\State $\circlearrowright P_w$: keep trace of new or modified group
		\EndFor
		\ForAll{$\mathit{new\_or\_modified\_group} \in P_w$}
		\State $\circlearrowright A$: get or update attributes in $G$,  update info for tf-idf representation in $I$
		\State $\circlearrowright P_w$: add info about modified group, if required
		\EndFor
	\end{algorithmic}
\end{algorithm}	

\medskip

\begin{algorithm}[!htbp]
	\small
	\caption{\textbf{2.2} \ - \ Step 2: \textsc{apply\_constraints}}
	\begin{algorithmic}[1]
		\Require $A$ (elements used: $G$, $B$, $R$, $I$), $P_w$
		\Ensure updates $B, R, I$ inside $A$; updates $P_w$
		\vspace*{3pt}\Algphase{Preliminary updates for processing completed during step 1}\vspace*{3pt}
		\ForAll{$\mathit{modified\_group} \in P_w$}
		\State $\circlearrowright A$: update $B$ and $I$ for new posts in $\mathit{modified\_group}$
		\EndFor
		\ForAll{$\mathit{new\_group} \in P_w$}
		\State $\circlearrowright A$: update related posts info in $I$ for $\mathit{new\_group}$
		\EndFor
		\vspace*{3pt}\Algphase{Dealing with must-link constraints for related groups}\vspace*{3pt}
		\State $M^{r} \leftarrow$ get related posts match matrix between units (new groups $+$ bundles)
		\State $m^r \leftarrow$ identify units to merge from $M^{r}$
		\ForAll{$\mathit{set\_to\_merge} \in m^r$}
		\If{$\mathit{set\_to\_merge}$ contains 0 bundle}
		\State $\circlearrowright A$: create bundle with new group(s) in $B$ and $R$
		\Else
		\If{$\mathit{set\_to\_merge}$ contains $\ge 2$ bundles}
		\State $\circlearrowright A$: merge bundles (into oldest)  in $B$ and $R$
		\EndIf
		\If{$\mathit{set\_to\_merge}$ contains $\ge 1$ new group(s)}
		\State $\circlearrowright A$: add new group(s) to bundle  in $B$ and $R$
		\EndIf
		\EndIf
		\State $\circlearrowright P_w$: keep info about new or modified bundle(s)
		\EndFor
	\end{algorithmic}
\end{algorithm}	

\medskip

\begin{algorithm}[!htbp]
	\small
	\caption{\textbf{2.3} \ - \ Step 3: \textsc{perform\_clustering}}
	\begin{algorithmic}[1]
		\Require $A = \{G, B, C,  R, I, T\}$, $P_w$, $\mathit{node}$ (from $H$), $\Theta$
		\Ensure updates clusters and relations in $T$ or $C$ and $R$ inside $A$ 
		\vspace*{3pt}\Algphase{Preliminary updates for processing done during steps 1 and 2}\vspace*{3pt}
		\ForAll{$\mathit{modified\_group} \in P_w$}
		\State $\circlearrowright A$: update $C$ for new posts in $\mathit{modified\_group}$
		\EndFor
		\ForAll{$\mathit{modified\_bundle} \in P_w$}
		\State $\circlearrowright A$: update $C$ for new groups added and old bundles merged into $\mathit{modified\_bundle}$,
		\Statex\hspace*{34pt} update $R$ for clusters forced to merge
		\EndFor
		\vspace*{3pt}\Algphase{Updating clusters using a batch clustering method}\vspace*{3pt}
		\State $\mathit{repres} \leftarrow$ get representation (as specified in $\Theta$) for units (new bundles $+$ clusters)
		\State $D \leftarrow$ get dissimilarity matrix (as specified in $\Theta$) between units from $\mathit{repres}$
		\State \Call{call\_clustering\_function}{$D$, $\Theta$, $\mathit{node}$}: $\mathit{labels} \leftarrow$ new cluster labels for units
		\State $m^c \leftarrow$ identify units to merge from $\mathit{labels}$
		\ForAll{$\mathit{set\_to\_merge} \in m^c$}
		\If{$\mathit{set\_to\_merge}$ contains 0 cluster}
		\State $\circlearrowright A$: create new cluster in $T$ or $C$ and $R$
		\Else
		\If{$\mathit{set\_to\_merge}$ contains $\ge 2$ clusters}
		\State $\circlearrowright A$: merge clusters (into oldest) in $T$ or $C$ and $R$
		\EndIf
		\If{$\mathit{set\_to\_merge}$ contains $\ge 1$ new bundle(s)}
		\State $\circlearrowright A$: add new bundle(s) to cluster in $T$ or $C$ and $R$ 
		\EndIf
		\EndIf
		\EndFor
	\end{algorithmic}
\end{algorithm}

\medskip

\begin{algorithm}[!htbp]
	\small
	\caption{\textbf{2.4} \ - \ Step 4: \textsc{detect\_inactive\_clusters}}
	\begin{algorithmic}[1]
		\Require $A = \{G, B, C, R, I\}$, $I^\slashed{a}$, $\Theta$
		\Ensure updates $G, B, C, R, I$ inside $A$; updates $I^\slashed{a}$,
		\Statex\hspace*{23pt} returns $C^\slashed{a}_w$ containing clusters declared inactive
		\State Initialize $C^\slashed{a}_w$
		\ForAll{$\mathit{cluster} \in C$}
		\State $\circlearrowright A$: update $\mathit{cluster}$'s activity model and status in $C$ according to $\Theta$
		\If{$cluster$ is declared inactive}
		\State $\circlearrowright C^\slashed{a}_w$: add $\mathit{cluster}$ along with its groups, bundles, and rows from $R$
		\State $\circlearrowright A$: remove $\mathit{cluster}$ in $C$, $G$, $B$, $R$ and update info in $I$ accordingly
		\State $\circlearrowright I^\slashed{a}$: update to account for new inactive cluster
		\EndIf
		\EndFor\\
		\Return $C^\slashed{a}_w$
	\end{algorithmic}
\end{algorithm}

\newpage

\subsubsection{Text Processing to Obtain Terms Per Group}\label{app:NLP}

During step 1 of a segment processing (see Algorithm \ref{algo:processSegment}), values of data attributes at the group level are obtained (as mentioned in Section \ref{sec:processingSteps}). One of these attributes is a bag-of-words representation of the text of the original post of the group. This simple representation is defined as the frequencies of terms in the text, whatever their order. To obtain these terms, we use regular expressions and the Python library NLTK \cite{Bird2009}. We chose to do the following for the text of each group, using common natural language processing techniques \cite{Jurafsky2009}.
\begin{enumerate}
	\item The text is cleaned by:
	\begin{enumerate}
		\item removing informal repost introductions (substrings looking like ``RT @user\_alias'' at the beginning of the text) or Youtube introductions (e.g., ``I liked a @YouTube video''), if any;
		\item removing URLs (which are in shortened form inside the text), if any; 
		\item removing truncated words, if any;
		\item replacing emoticons by the word ``emoticon'' surrounded by spaces, if any;
		\item adding spaces around recognized emojis, if any;
		\item transforming to lower cases.
	\end{enumerate}
	\item The cleaned text is tokenized into words (isolating punctuation marks, so hashtags and user mentions lose their prefix \# and @, respectively).
	\item Punctuation marks are removed.
	\item Stopwords are removed (if a list of stopwords is available in NLTK for the language used, which is the case for English).
	\item Remaining words are stemmed (if a stemmer is available in NLTK for the language used; Porter is used for English, Snowball for other available languages).
\end{enumerate}

\noindent In the end, we obtain a series of terms $\tau$ and we count the number of occurrences of each term in the text of the group $g$. This gives the frequencies $f_{\tau, g}$ for all $\tau \in g$ mentioned in Section \ref{sec:repres}. Note that since micropost texts are short, not many terms are duplicated in a group $g$ and most $f_{\tau, g}$ take the value 1.

Our choices regarding text processing were based on the following points:
\begin{itemize}
	\item Stopword removal involves omitting the most frequent words in the language used, which prevents them from having too great an influence on the calculated dissimilarities.
	\item When tf-idf representations are used, the idf weights also reduce the importance of the most frequent terms in the active part of the stream.
	\item Thanks to stemming, certain words that differ in their raw form but share the same stem (because they belong to the same word family or are inflected forms of the same word) can be identified as common to two units, which improves the assessment of dissimilarities.
	\item Stopword removal and stemming help reduce the total number of terms in the collection of documents, therefore reducing the sparseness of the bag-of-words representation.
\end{itemize}

\newpage

\subsection{Definitions}

\medskip

\subsubsection{Representations}\label{app:repres}

\medskip

\paragraph*{Constrained Groups Weight in Representations}
\mbox{}\\ \vspace{-6pt}

Representations for data units to be clustered are gathered into a Document-Term Matrix (DTM) as mentioned in Section \ref{sec:repres}. This matrix is based on term frequencies in units defined as $f_{\tau, u} = \sum_{g \in u} f_{\tau, g} n_g \iota_g$, 
where $f_{\tau, g}$ is the frequency of term $\tau$ in group $g$ belonging to unit $u$, $n_g$ is the number of posts in $g$ and $\iota_g$ is a weight allowing to disregard constrained groups from representations when defined as follows:
$$\iota_g = \left\{
\begin{array}{rl}
	1 & \begin{array}{l}
		\text{if } g \text{ is not constrained (because it initiates a conversation),}\\
		\text{or if all groups in the same unit as } g \text{ are constrained}
	\end{array}\\
	0 & \text{otherwise.}
\end{array}
\right.$$
In that definition, a weight of zero is given to constrained groups, except if their unit does not contain any unconstrained group, since every unit needs a non-null representation. This exception is possible because the unconstrained group that initiated the conversation to which a constrained group belongs might not be present in the active stream. This happens when the initiating group was published before the beginning of the stream monitoring or when it has been removed from memory because its cluster was archived. Note that it would also be possible to take into account constrained groups in $f_{\tau, u}$, but to give them a lower weight (e.g., 0.5 instead of 0) than initiating, therefore unconstrained, groups.

\paragraph*{Contents of the Document-Term Matrix}
\mbox{}\\ \vspace{-6pt}

In a DTM, rows refer to documents (here data units which are bundles or clusters of posts) in a collection (here the active part $A$ of the microblog stream) and columns to terms. Let us represent a row in the DTM by the vector
$$\text{\textbf{v}}_u = (\text{v}_{u, \tau_1}, \text{v}_{u, \tau_2}, \ldots, \text{v}_{u, \tau_p}),$$
where $P$ is the total number of unique terms seen in $A$. We considered two types of contents for the DTM: binary presence indicators and tf-idf weights, respectively defined $\forall \ u, \tau \in A$ as follows:
$$\text{v}^{0/1}_{u, \tau} = \left\{
\begin{array}{rl}
	1 & \text{if } f_{\tau, u} \ge 1\\
	0 & \text{otherwise}
\end{array}
\right. \quad \text{and}$$
$$\text{v}^{tfidf}_{u, \tau} = tf(\tau, u) \times idf(\tau, A) = \frac{f_{\tau, u}}{\sum_{\rho = 1}^p f_{\tau_{\rho}, u}} \times \log{\left( \frac{n_A}{n_{\tau, A}} \right)},$$
where $f_{\tau, u}$ is the frequency of $\tau$ in $u$ defined above, $n_A$ is the total number of posts in $A$ and $n_{\tau, A}$ is the number of posts in $A$ containing $\tau$. To build tf-idf weights, we chose to use relative term frequencies $tf(\tau, u)$, to take into account the highly variable size of units. Also, as a measure of how much information a term provides, the most common definition of inverse document frequencies $idf(\tau, A)$ was selected, that is the logarithm of the inverse of the fraction of posts containing the term. The counts $n_A$ and $n_{\tau, A}$ forming that fraction are updated each time a new stream segment is processed, so they are always true to the current state of $A$. This is a form of incremental tf-idf representation.

\medskip

\subsubsection{Dissimilarities}\label{app:dissim}

\medskip

\paragraph*{Jaccard dissimilarity}
\mbox{}\\ \vspace{-6pt} 

For a binary DTM, we use the Jaccard dissimilarity (or distance), defined between any pair of units $u_k$ and $u_l$ as follows:
$$diss^J(u_k, u_l) = 1 - \frac{\sum_{\rho = 1}^p I_{k, \rho}I_{l, \rho}}{\sum_{\rho = 1}^p I_{k, \rho} + \sum_{\rho = 1}^p I_{l, \rho} - \sum_{\rho = 1}^p I_{k, \rho}I_{l, \rho}},$$
where $I_{\kappa, \rho} = \text{v}^{0/1}_{u_{\kappa}, \tau_{\rho}}$ is the indicator for the presence of term $\tau_{\rho}$ in unit $u_{\kappa}$, for $\kappa = k$ or $l$. If units $u_k$ and $u_l$ are seen as sets of terms, $diss^J(u_k, u_l)$ is 1 minus the size of the intersection of the two sets (number of terms in common) divided by the size of the union of the two sets (number of terms found in at least one of the units). 

\paragraph*{Cosine dissimilarity}
\mbox{}\\ \vspace{-6pt} 

For a DTM containing tf-idf weights, we use the cosine dissimilarity. This standard dissimilarity is defined between $u_k$ and $u_l$ as:
$$diss^{cos}(u_k, u_l) = 1 - \frac{\sum_{\rho = 1}^p \omega_{k, \rho}\omega_{l, \rho}}{\sqrt{\sum_{\rho = 1}^p \omega^2_{k, \rho}}\sqrt{\sum_{\rho = 1}^p \omega^2_{l, \rho}}},$$
where $\omega_{\kappa, \rho} = \text{v}^{tfidf}_{u_{\kappa}, \tau_{\rho}}$ is the tf-idf weight defined above for term $\tau_{\rho}$ in unit $u_{\kappa}$,  for $\kappa = k$ or $l$. If units $u_k$ and $u_l$ are seen as vectors, $diss^{cos}(u_k, u_l)$ is 1 minus the cosine of the angle between the two vectors in the representation space, defined as the dot product between the vectors divided by the product of the vectors' magnitudes.

\paragraph*{Adjusted cosine dissimilarity}
\mbox{}\\ \vspace{-6pt} 

We experimented with a third dissimilarity, which is an adjusted version of the cosine dissimilarity. It is defined as follows:
$$diss^{ac}(u_k, u_l) = \left\{
\begin{array}{ll}
	1 & \text{if } u_k \text{ and } u_l \text{ have only 1 term in common,}\\
	& \text{but do not both contain only 1 term}\\
	diss^{cos}(u_k, u_l) & \text{otherwise.}
\end{array}
\right.$$
With this dissimilarity, a unique common term is not enough to be considered alike and clustered together (except if both units contain only one term). This adjustment is an adaptation of a proposition by Sankaranarayanan et al. \cite{Sankaranarayanan2009}.

\bigskip

\subsubsection{External Cluster Validity Indices}\label{app:eCVI}

As mentioned in Section \ref{sec:responses}, the primary data units used to calculate external Cluster Validity Indices (CVIs) are groups of reposts from the annotated Riot dataset satisfying the following:
\begin{itemize}
	\item are initiating groups (constrained groups are omitted because their assignation to a cluster was forced),
	\item were given a relevant manual tag (groups not annotated or annotated with a tag not of interest are omitted).
\end{itemize}
A total of 992 groups meet these conditions. In the automatic partition obtained from CoDyClust, these groups can be found in both active and inactive clusters.

\medskip

\paragraph*{Confusion Matrix}
\mbox{}\\ \vspace{-6pt}

Every external CVI used is based on a classification of all possible pairs formed with two of the considered groups into the four categories presented in Table \ref{tab:confusionMatrix}. Since 992 groups are considered, we have $491 \ 536$ $\left(\frac{992 \cdot (992-1)}{2}\right)$ pairs of groups. The confusion matrix in Table \ref{tab:confusionMatrix} contains the frequencies TP, FP, FN and TN, which are, respectively, the numbers of true positives, false positives, false negatives and true negative found among the pairs of groups \cite{Manning2008}. For our motivating application, the worst mistake is to place in the same cluster two groups that do not have the same tag. So we prioritize minimizing FP, but we also aim for a small FN.

\bigskip
\begin{table}[!htbp]
	\centering\small
	\captionsetup{width=\textwidth}
	\caption{Confusion matrix: Comparison by pair of groups between an automatic (CoDyClust output = predicted clustering) and a manual partition (Riot annotations, considered as the true clustering)}
	\label{tab:confusionMatrix}
	\begin{tabular}{c|cc}
		\textbf{Automatic partition $\rightarrow$} & Pair in the &      Pair in \\ 
		\textbf{Manual partition $\downarrow$}     & same cluster & different clusters \\
		\midrule
		Pair with the same tag   & True Positive (TP)  & False negative (FN) \\ 
		Pair with different tags & False Positive (FP) & True Negative (TN)  \\
	\end{tabular}
\end{table}
\bigskip

\medskip

\paragraph*{Precision}
\mbox{}\\ \vspace{-6pt} 

The precision is defined from the frequencies in the confusion matrix as follows:
$$\text{P} = \frac{TP}{TP + FP}.$$
It is the proportion of pairs of groups with the same manual tag among pairs of groups placed in the same cluster in the automatic partition. Having a small FP, our priority, means having a high precision.

\medskip

\paragraph*{Recall}
\mbox{}\\ \vspace{-6pt} 

The recall is defined from the frequencies in the confusion matrix as follows:
$$\text{R} = \frac{TP}{TP + FN}.$$
It is the proportion of pairs of groups placed in the same cluster in the automatic partition among pairs of groups with the same manual tag.

\medskip

\paragraph*{F\textsubscript{$\beta$}-score}
\mbox{}\\ \vspace{-6pt} 

The F\textsubscript{$\beta$}-score is defined from the precision and recall as follows:
$$\text{F}_{\beta}\text{-score} = \frac{(\beta^2 + 1) \cdot \text{P} \cdot \text{R}}{\beta^2 \cdot \text{P} + \text{R}} = \frac{1}{\frac{\beta^2}{1 + \beta^2} \cdot \frac{1}{R} + \frac{1}{1 + \beta^2} \cdot \frac{1}{P}}, \quad \text{for a fixed} \quad \beta \ge 0.$$
It combines precision and recall while allowing to control the weight of each quantity in the trade-off. The standard F\textsubscript{1}-score ($\beta = 1$) is the harmonic mean of precision and recall and gives an equal weight to both quantities. Fixing $\beta < 1$ gives more weight to precision and $\beta > 1$ more weight to recall. We chose to give much more importance to precision than recall by using $\beta = 0.25$, as explained in Section \ref{sec:responses}.

\bigskip

\bigskip

\subsubsection{Internal Cluster Validity Indices}\label{app:iCVI}

Internal CVIs used as experimental responses combine measures of compactness within clusters and separation between clusters, both to be maximized. We present here their mathematical definitions using the notation introduced in Table \ref{tab:notationICVI}.

\begin{table}[!htbp]
	\centering\small
	\captionsetup{width=\textwidth}
	\caption{Notation for internal CVI definitions}
	\label{tab:notationICVI}
	\begin{tabular}{ll}
		\toprule
		$g_i$, $g_j$ & primary units: $i^{\text{th}}$ and $j^{\text{th}}$ \textbf{groups} of reposts\\
		$c_k$, $c_l$ & $k^{\text{th}}$ and $l^{\text{th}}$ \textbf{clusters}\\
		$c^i$ & the \textbf{cluster} to which the $i^{\text{th}}$ group belongs\\
		$S^*$ & data \textbf{stream} (active and inactive part combined), constrained groups omitted \\
		$e\setminus se$ & entity $e$ from which sub-entity $se$ is \textbf{removed}, where $e$ can be a cluster or $S^*$\\
		$\tilde{e}$ & \textbf{centroid} of entity $e$, where $e$ can be a cluster or $S^*$\\
		$ng_c$ & \textbf{number of groups} in cluster $c$\\
		$ng$ & total \textbf{number of groups} in $S^*$ \\
		$nc$ & total \textbf{number of clusters} in $S^*$\\
		$diss(e_a, e_b)$ & cosine \textbf{dissimilarity} between tf-idf representations of 2 entities,\\
		&  where $e$ can be a group, a cluster or $S^*$\\
		\bottomrule
	\end{tabular}
\end{table}

In the paper, we only present results for one internal CVI: the average silhouette index. However, we also calculated in the preliminary experimental phase a modified version of the Davies-Bouldin index and generalized versions of the Calinski-Harabasz and the Dunn indices. Here are definitions for the four internal CVIs aforementioned, that we all calculated using the cosine dissimilarity on tf-idf representations to ensure comparability of performance measures across treatments using different dissimilarities. The cosine was chosen for that task because it is the most commonly used dissimilarity in the literature on micropost clustering and it uses a more fine-grained information than the Jaccard dissimilarity on binary representations. 

\paragraph*{Silhouette Index}
\mbox{}\\ \vspace{-6pt}

The silhouette index we used is the overall average silhouette width proposed by Rousseeuw \cite{Rousseeuw1987}. It is defined as
$$Sil = \frac{1}{ng} \sum_{g_i \in S^*} sil(g_i),$$
with
$$sil(g_i) = \left\{
\begin{array}{ll}
	0 & \text{if group } g_i \text{ is alone in its cluster,}\\
	\frac{b(g_i) - a(g_i)}{\max(a(g_i), b(g_i))} & \text{otherwise;}
\end{array}
\right.$$
where
$$a(g_i) = \frac{1}{ng_{c^i} - 1}\sum_{g_j \in c^i\setminus g_i} diss(g_i, g_j)$$
is the average dissimilarity between a primary unit $g_i$ and another unit $g_j$ in the same cluster $c^i$ and
$$b(g_i) = \min_{c_k \in S^*\setminus c^i} \left( \frac{1}{ng_{c_k}} \sum_{g_j \in c_k} diss(g_i, g_j) \right)$$
is the smallest average dissimilarity between $g_i$ and the units in a cluster of which $g_i$ is not a member.\\

\noindent Characteristics:
\begin{itemize}
	\item Small $a(g_i)$ are indicators of compact clusters and large $b(g_i)$ are indicators of well separated clusters. So, in principle, the higher the silhouette index, the better the clustering. We typically want to maximize the value of this index.
	\item This index requires the computation of all $ng(ng-1)/2$ group-group dissimilarities. It has the highest computational complexity among the internal CVIs presented here.
	\item $Sil$ is defined only if $2 \leq nc \leq ng - 1$. Also, the denominator of $sil(g_i)$ is a normalization term causing the index value to be between -1 and 1 inclusively. So the domain of $Sil$ is $[-1, 1]$.
\end{itemize}

\medskip

\paragraph*{Modified Davies-Bouldin Index}
\mbox{}\\ \vspace{-6pt}

The Davies-Bouldin (DB) index was originally proposed in \cite{Davies1979}. The modified version we used was proposed in \cite{Kim2005}. It is defined as
$$DB = \frac{1}{nc} \sum_{c_k \in S^*} \left( \frac{\max_{c_l \in S^*\setminus c_k} \left(W(c_k) + W(c_l)\right)}{\min_{c_l \in S^*\setminus c_k} diss(\tilde{c_k}, \tilde{c_l})} \right),$$
where $$W(c)= \frac{1}{ng_{c}} \sum_{g_i \in c} diss(g_i, \tilde{c})$$
is the average dissimilarity between a group in cluster $c$ and the centroid of the cluster.\\

\noindent Characteristics:
\begin{itemize}
	\item When compactness within cluster increases, the numerator of $DB$ decreases. When separation between clusters increases, the denominator of $DB$ increases. So the lower the modified Davies-Bouldin index, the better the clustering. We want to minimize the value of this index.
	\item This index requires the computation of group-centroid dissimilarities within clusters and centroid-centroid dissimilarities between clusters, for a total of $ng + nc(nc-1)/2$ dissimilarities to compute.
	\item The value of $DB$ is always greater or equal to zero.
\end{itemize}

\medskip

\paragraph*{Generalized Calinski-Harabasz Index}
\mbox{}\\ \vspace{-6pt}

The Calinski-Harabasz (CH) index was proposed in \cite{Calinski1974}. It is commonly defined with the Euclidean distance but here we generalize it to any dissimilarity measure with the following definition: 
$$CH = \frac{SSB/(nc - 1)}{SSW/(ng-nc)}$$
where
$$SSB = \sum_{c_k \in S^*} ng_{c_k} \cdot diss^2(\tilde{c_k}, \tilde{S^*})$$
is the generalized between sum of squares and
$$SSW = \sum_{g_i \in S^*} diss^2(g_i, \tilde{c^i})$$
is the generalized within sum of squares.\\

\noindent Characteristics:
\begin{itemize}
	\item A large $SSB$ value indicates well separated clusters and a small $SSW$ value indicates compact clusters. So the higher the generalized Calinski-Harabasz index, the better the clustering. We want to maximize the value of this index.
	\item This index requires the computation of group-centroid dissimilarities within clusters and cluster centroid-stream centroid dissimilarities, for a total of $ng + nc$ dissimilarities to compute. It has the lowest computational complexity among the internal CVIs presented here.
	\item The value of $CH$ is always greater or equal to zero.
\end{itemize}

\medskip

\paragraph*{Generalized Dunn Index}
\mbox{}\\ \vspace{-6pt}

The Dunn index was originally proposed in \cite{Dunn1974}. The generalized version we used was proposed in \cite{Bezdek1998} (variant named gD43 in \cite{Arbelaitz2013}). It is defined as
$$Dunn = \frac{\min_{c_k, c_l \in S^*, k \neq l} diss(\tilde{c_k}, \tilde{c_l})}{\max_{c_k \in S^*} \Delta(c_k)},$$
where
$$\Delta(c) = \frac{2}{ng_{c}} \sum_{g_i \in c} diss(g_i, \tilde{c})$$
is 2 times the average dissimilarity between a group in cluster $c$ and the centroid of the cluster ($\Delta(c) = 2 W(c)$ from DB definition).\\

\newpage

\noindent Characteristics:
\begin{itemize}
	\item When separation between clusters increases, the numerator of $Dunn$ increases. When compactness within clusters increases, the denominator of $Dunn$ decreases. So the higher the generalized Dunn index, the better the clustering. We want to maximize the value of this index.
	\item This index requires the computation of group-centroid dissimilarities within clusters and centroid-centroid dissimilarities between clusters, for a total of $ng + nc(nc-1)/2$ dissimilarities to compute.
	\item The domain of $Dunn$ is $[0, 1]$.
\end{itemize}

\bigskip

\subsection{Automatic Hyperparameter Tuning}\label{app:autoTuning}

The processing steps we propose to automate hyperparameter tuning are outlined in Section \ref{sec:autoTuning}. Here, we formally describe these steps in Algorithm 4.1, according to which users have to specify the following settings in the configuration $\Theta$ in order to define a tuning strategy:
\begin{itemize}
	\item the initial hyperparameter value search grid (starting value for $H$);
	\item the definition of the search stages: number of stages and cumulative post counts at which stages end;
	\item the node selection procedure for each stage: index to measure, frequencies of measurement, aggregation statistics (if needed) and criteria to select nodes.
\end{itemize}

\begin{algorithm}[!htbp] 
	\caption{\textbf{4.1} \ - \textsc{tune\_hyperparameter} from CoDyClust}
	\begin{algorithmic}[1]
		\Require $A$, $H$, $\Theta$ 
		\Ensure updates $A$ and $H$
		\If{time to calculate indices is reached according to $\Theta$}
		\State Calculate indices $\forall \ \mathit{node} \in H$ and store them in $A$
		\If{end of stage is reached according to $\Theta$}
		\State Select node(s) following settings in $\Theta$
		\State Remove unselected nodes from $H$
		\If{end of tuning is reached according to $\Theta$}
		\State Create copy of data for the selected node in $A$
		\State Archive tuning results
		\EndIf
		\EndIf
		\EndIf
	\end{algorithmic}
\end{algorithm}	

In this section, we give more information about the initial search grid, the search stages and the node selection procedure, then we present two hyperparameter tuning strategies that we developed.

\subsubsection{Initial Hyperparameter Value Search Grid}\label{sec:HTsearch}

The starting value, noted $H(t_0)$, given to the hyperparameter value search grid, was defined for the two clustering methods we experimented with as follows:
\begin{itemize}
	\item HAC: $H(t_0) = \{\texttt{Threshold} \in \{0.01, 0.02, \ldots, 0.99\}\}$, 
	\item DBSCAN: $H(t_0) = \{\texttt{Eps} \in \{0.01, 0.02, \ldots, 0.99\} \times \texttt{MinPts} \in \{3, 5, 10\}\}$.
\end{itemize}

HAC, whatever the linkage, has one hyperparameter: a \texttt{Threshold} defined as the maxi\-mum dissimilarity between two units for them to be clustered together (i.e. the height at which the dendrogram is cut). This hyperparameter is continuous over the same domain as the dissimilarity used, here always $[0,\,1]$. Therefore, for HAC, we used the initial search grid $\{\texttt{Threshold} \in \{0.01, 0.02, \ldots, 0.99\}\}$ containing 99 nodes. The domain's bounds were not considered because they represent limit cases likely to encounter numerical problems while leading to partitionings not of interest.

DBSCAN has two hyperparameters \cite{Ester1996}: \texttt{Eps}, the maximum dissimilarity between two units for them to be considered in the same neighborhood ($\text{\texttt{Eps}}\,\in\,[0,\,1]$), and \texttt{MinPts}, the minimum number of points in a neighborhood for a point to be considered as a core point ($\text{\texttt{MinPts}}\,\in\,\{2, \ldots, nu\}$ where $nu$ is the number of units to be clustered). The initial search grid that we used for this method was $\{\texttt{Eps} \in \{0.01, 0.02, \ldots, 0.99\} \times \texttt{MinPts} \in \{3, 5, 10\}\}$. Since $\texttt{Eps}$ is similar in definition to the HAC \texttt{Threshold}, we used the same initial values for it, for the same reasons. For the discrete \texttt{MinPts} hyperparameter, we tried three values. Considering that \texttt{MinPts=2} makes DBSCAN equivalent to single linkage HAC, the smallest \texttt{MinPts} value tested was 3. The value 5 was also tested since it is the default value for \texttt{MinPts} in the DBSCAN implementation used (\texttt{DBSCAN} function from the Python library scikit-learn \cite{scikit-learn}). Finally, \texttt{MinPts=10} was considered among initial values because it was used in \cite{Ibrahim2018}. Every combination of \texttt{Eps} and \texttt{MinPts} initial values was part of the 2D search grid, thereby containing 297 nodes.

\medskip

\subsubsection{Search Stages}

It was decided that the search would be divided into two stages. When automatic hyperparameter tuning is performed at the beginning of a stream monitoring, stage 1 occurs over the [0, 5k] portion of the stream and stage 2 over the (5k, 15k] portion. At the end of stage 1, the search grid is roughly downsized; then a single node is chosen at the end of stage 2.

\paragraph*{Stage 1:}
The first stage starts when stream monitoring begins and ends when 5k posts have been processed. During that stage, clusterings are conducted in parallel for all nodes of the initial search grid. At the end of stage 1, the Relative Number of Clusters (RNC), defined as $nc/ng$ (using the notation from Table \ref{tab:notationICVI}), and an internal CVI, for example the silhouette index or the modified Davies-Bouldin (DB) index, are calculated for each grid node. From these, non-promising nodes are discarded, downsizing the search grid to speed up computation.

\paragraph*{Stage 2:}
The second stage follows the first stage and ends when a cumulative sum of 15k posts have been processed. During that stage, a clustering is carried out for each remaining node of the search grid. The chosen internal CVI is calculated, per node, each time 1k additional posts have arrived. This gives a total of 11 repeated internal CVI measures (1 from the end of stage 1 plus 10 obtained during stage 2) for each node of the truncated grid, forming 11 curves. Having 11 curves makes it possible to assess of their central tendency and dispersion. Through a selection procedure defined below, these values are used to choose a single node at the end of this final hyperparameter tuning stage.

\medskip

\subsubsection{Node Selection Procedure}\label{app:nodeselect}

\medskip

\paragraph*{Search Grid Reduction} 
\mbox{}\\ \vspace{-6pt}

The reduction procedure used at the end of the first hyperparameter tuning stage to roughly discard nodes of the search grid is mostly based on a simple descriptive statistic: the RNC. We use here the notation $rnc(h)$ to represent it as a function of $h$, the continuous hyperparameter \texttt{Threshold} for HAC or \texttt{Eps} for a fixed \texttt{MinPts} when DBSCAN is used. Since not enough or too much aggregation both lead to useless clusterings, we drop $h$ values at the limits of their domain associated with the highest and lowest  $rnc(h)$ values observed. For DBSCAN, $h$ values are first discarded separately for each \texttt{MinPts} value, then we select the \texttt{MinPts} value leading to the best internal CVI value. This always leads to a truncated search grid in one dimension.

\begin{figure}[!htbp]
	\centering
	\includegraphics[width=0.7\textwidth]{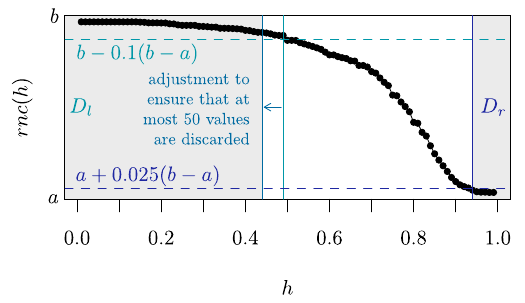}
	\caption{Example of determination of regions $D_l$ and $D_r$ (shaded) containing \texttt{Threshold} or \texttt{Eps} values (continuous hyperparameter $h$, for a fixed \texttt{MinPts} value if DBSCAN is used) to discard from the initial search grid based on their associated RNC values.}
	\label{fig:gridreduc}
\end{figure}

\subparagraph*{Procedure to discard $h$ values:}
(illustrated in Figure \ref{fig:gridreduc})

\begin{enumerate}
	\item We define two sets of non-promising $h$ values in $H(t_0)$ (per value of \texttt{MinPts} for DBSCAN): $D_l$ for low $h$ values toward 0, the left boundary of the $h$ domain, and $D_r$ for high $h$ values close to 1, the right boundary of the $h$ domain. These sets are defined based on the minimum and maximum observed values of $rnc(h)$ over $H(t_0)$, noted $a = \min_{h \in H(t_0)} rnc(h)$ and $b = \max_{h \in H(t_0)} rnc(h)$, as follows:
	\begin{equation*}
		\begin{aligned}
			D_l & = \{h \in H(t_0) \ | \ rnc(h) > b - 0.1 (b - a)\} \quad \text{and} \\
			D_r & = \{h \in H(t_0) \ | \ rnc(h) < a + 0.025 (b - a)\}.
		\end{aligned}
	\end{equation*}
	We consider as non-promising $h$ values for which $rnc(h)$ is higher than its maximum $b$ minus a fraction of its range ($b - a$) (set $D_l$) or lower than its minimum $a$ plus a fraction of its range (set $D_r$). Values in $D_l$ lead to not enough aggregation, associated with low recall whereas values in $D_r$ lead to too much aggregation, associated with low precision. The factor in front of the range is taken larger for $D_l$ (0.1) than for $D_r$ (0.025) because experimental results indicate that the optimal $h$ is closer to 1 than to 0. Dropping the smallest $h$ values, the ones leading to the largest number of clusters, helps reduce computational time because more clusters means slower processing.
	
	\item Without enough nodes, the final selection might not work properly. Therefore, if $D_l$ and $D_r$ together contain more than 50 values, $D_l$ is shortened by lowering its upper bound until $|D_l|+|D_r| = 50$, where $|\cdot|$ denotes the number of elements in a set. 
	
	\item Values in $D_l$ and $D_r$ are discarded from $H(t_0)$. This always leads to a single truncated search grid denoted $H(t_1)$ for HAC, whereas for DBSCAN we obtain many truncated 1D grids, one for each value $m$ of \texttt{MinPts} $\in H(t_0)$, denoted $H^m(t_1)$.
\end{enumerate}

\subparagraph*{Procedure to discard \texttt{MinPts} values:}
When DBSCAN is used, we also reduce the search grid along the dimension associated with \texttt{MinPts} by selecting a single value for that hyperparameter. The rejection of two \texttt{MinPts} values greatly reduces the number of clusterings to perform without noticeably compromising the quality of the results, since \texttt{MinPts}'s impact on the clustering is modest compared to \texttt{Eps}'s impact. To select a \texttt{MinPts} value, we use the internal CVI that is also going to be used for the final node selection at the end of hyperparameter tuning. Let $y_{t_1}(h, m)$ be the value of the internal CVI measured after stage 1 for \texttt{Eps} $= h$ and \texttt{MinPts} $= m$. We calculate the average of the internal CVI values over kept \texttt{Eps} values for each \texttt{MinPts} value as: $$\bar{y}^m_{t_1} = \sum_{h \in H^m(t_1)} y_{t_1}(h, m)/|H^m(t_1)| \qquad \text{for} \quad m \in H(t_0).$$ We keep the \texttt{MinPts} value associated with the optimal average (maximum or minimum depending on the internal CVI used). In the end, we obtain a single one dimensional truncated hyperparameter search grid $H(t_1)$ in which only the value of \texttt{Eps} varies. 

\medskip

\paragraph*{Final Selection}
\mbox{}\\ \vspace{-6pt}

A single node of the truncated search grid, representing a value of the continuous hyperparameter $h$, is selected from $H(t_1)$ at the end of the second and last search stage using a hyperparameter tuning strategy. For the two strategies that we developed, we start by aggregating, per node $h$ of $H(t_1)$, the 11 repeated measurements of the internal CVI taken every 1k posts from 5k to 15k cumulative posts in the stream ($y_{t_1}(h), y_{t_2}(h), \ldots, y_{t_{11}}(h)$). Each strategy uses a different aggregation statistic, but both fall into the category of empirical order statistics. By definition, the $i^\text{th}$ empirical order statistic of the sample of $y$ values for node $h$ is the sample's $i^\text{th}$-smallest value, denoted $y_{(i)}(h)$. Afterwards, a single node is selected based on a smoothed curve of aggregated internal CVI values over $H(t_1)$. The selection procedures developed, described below, are somehow approximative, but precise enough for our needs, easy to implement and fast to run.

\medskip

\subsubsection{Hyperparameter Tuning Strategies}\label{app:HTS}

Guided by the results from our preliminary experimental phase, presented in Appendix \ref{app:prelim_phase}, we developed two hyperparameter tuning strategies called \textit{ElbowS} and \textit{MinDB}, using the silhouette and DB index, respectively. With the ElbowS strategy, the median of the repeated silhouette measures from stage 2 is computed for each node of the truncated search grid. Then, the node where the sharpest downward elbow in the median silhouette curve is located is selected. For the MinDB strategy, the repeated DB measures from stage 2 are reduced to a single value by choosing the second largest value among them for each remaining node. Then, the node where the curve of aggregated DB values reaches its lowest local minimum is selected. Here are in-depth descriptions of these strategies.

\paragraph*{ElbowS Strategy}
\mbox{}\\ \vspace{-6pt}

The ElbowS strategy uses the average silhouette index as a measure of internal cluster validity, hence the letter S in its name. The aggregated silhouette curve is defined as $\tilde{y}(h) = y_{(6)}(h) \ \forall \ h \in H(t_1)$, so the median of the 11 repeated silhouette measures for each node $h$ of the truncated search grid $H(t_1)$. Since the silhouette index shows a good stability, such a simple statistic representing the central tendency of the repeated curves works well.

The $h$ value selected by the ElbowS strategy is the one where the aggregated silhouette curve presents the sharpest downward elbow. Since the silhouette is an index that we typically want to maximize, searching for an elbow in its curve rather that a maximum might come as a surprise. However, empirical results are clear (see Appendix \ref{app:prelim_phase}): it is the sharpest downward elbow in the silhouette curves that most often coincides with the maximum in the F\textsubscript{0.25}-score curve, not the maximum.

That elbow corresponds to the node of the search grid where the slope of the tangent of the median silhouette curve decreases the most rapidly. To detect that point automatically, the aggregated curve is smoothed and its numerical first and second order derivatives are evaluated. An $h$ value where both the first and second order derivatives are among the lowest is selected. The technical steps conducted to implement that procedure are the following:

\begin{enumerate}
	\item Smooth the aggregated CVI curve $\tilde{y}(h)$ with moving averages over windows centered at the point of interest containing that point plus 3 points to its left and 3 points to its right (if possible):\\ 
	$\hat{y}(h_{(i)}) = \frac{\tilde{y}(h_{(i-3)}) + \cdots + \tilde{y}(h_{(i+3)})}{7} \ \forall \ h_{(i)} \in H(t_1)$ (adapted  within 3 points of a border).\\
	This step aims at getting rid of the small scale variations of $y$ values between neighboring search grid nodes.
	\item Evaluate the numerical first order derivative of the smoothed curve by the central difference formula:\\
	$\hat{y}'(h_{(i)}) = \frac{\hat{y}(h_{(i+1)}) - \hat{y}(h_{(i-1)})}{h_{(i+1)} - h_{(i-1)}} \ \forall \ h_{(i)} \in H(t_1)$ (adapted at borders).
	\item Smooth the first order derivative curve $\hat{y}'(h)$ the same way the initial curve was smoothed:\\ 
	$\widehat{\hat{y}}'(h_{(i)}) = \frac{\hat{y}'(h_{(i-3)}) + \cdots + \hat{y}'(h_{(i+3)})}{7} \ \forall \ h_{(i)} \in H(t_1)$  (adapted  within 3 points of a border).
	\item Evaluate the numerical first order derivative of the smoothed first order derivative curve (with the same technique as the one used previously) to obtain an estimation of the second order derivative of the aggregated CVI curve:\\
	$\widehat{\hat{y}}''(h_{(i)}) = \frac{\widehat{\hat{y}}'(h_{(i+1)}) - \widehat{\hat{y}}'(h_{(i-1)})}{h_{(i+1)} - h_{(i-1)}} \ \forall \ h_{(i)} \in H(t_1)$ (adapted  at borders).
	\item Identify the three $h$ values (three instead of one because sometimes the aggregated CVI curve contains more than one downward elbow) where the estimated second order derivative $\widehat{\hat{y}}''(h)$ is the lowest.
	\item Among these three $h$ values, select the one with the lowest smoothed first order derivative $\widehat{\hat{y}}'(h)$. (In the very rare case that the three identified points have a positive first order derivative, the point with the highest smoothed aggregated CVI $\hat{y}(h)$ is selected.)
\end{enumerate}

\medskip

\paragraph*{MinDB Strategy}
\mbox{}\\ \vspace{-6pt}

The MinDB strategy uses the modified Davies-Bouldin (DB) index defined in Appendix \ref{app:iCVI} as a measure of internal cluster validity, hence the letters DB in its name. The aggregated DB curve is defined as $\tilde{y}(h) = y_{(10)}(h) \ \forall \ h \in H(t_1)$, the second largest of the 11 repeated measures for each node $h$ of the truncated search grid $H(t_1)$. If the measures were independent, this value could be interpreted as the upper bound of a confidence interval for the median, with a confidence level of about 82\%. The MinDB strategy does a trade-off between a minimal and a stable DB measure by minimizing that upper bound. Dispersion is taken into account because of the volatility often shown by the DB index.

The $h$ value selected by the MinDB strategy is the one where the aggregated DB curve reaches its lowest local minimum. To identify that value, the aggregated DB curve is smoothed and its numerical first order derivative is evaluated. Points where this derivative switches sign from non-positive to positive are detected as local minima. MinDB selects the $h$ value where the lowest of these minima is found. Here is a technical description of this procedure:

\begin{enumerate}
	\item[1) - 3)] The first three steps of this procedure are the same as the first three steps of the procedure to select a single node for the ElbowS strategy. The aggregated DB curve ($\tilde{y}(h)$) is smoothed ($\hat{y}(h)$), then its numerical first order derivative is evaluated ($\hat{y}'(h)$) and also smoothed ($\widehat{\hat{y}}'(h)$). 
	\item[4)] Identify local minima in the smoothed aggregated DB curve $\hat{y}(h)$ by points where the smoothed numerical first order derivative $\widehat{\hat{y}}'(h)$ is non-positive (horizontal or downward slope for $\hat{y}(h)$) immediately followed by a point where it is positive (upward slope for $\hat{y}(h)$), so points where $\widehat{\hat{y}}'(h)$ switches sign from negative or null to positive.
	\item[5)] If a single local minimum is found, select the $h$ value where it is located. If more than one local minimum are found, select the $h$ value where the minimum associated with the lowest smoothed aggregated DB value $\hat{y}(h)$ is found. If no local minimum is found, repeat the procedure without smoothing. (In the very rare case that still no local minimum is found, select the $h$ value associated with the smallest $\hat{y}(h)$.)
\end{enumerate}

Note that by choosing to base the selection criterion for the MinDB strategy on the smoothed numerical first order derivative (instead of on the raw numerical first order derivative), we obtain a safe choice for the continuous hyperparameter value in a region where the DB index is at its lowest level, while moving slightly away from the points where the DB index begins to increase.

\newpage

\section{Supplements About Experiments and Results}\label{app:experiments}

\bigskip

\subsection{Additional Information about Experimental Phases}\label{app:trt}

We conducted experiments during which different treatments were tested on four real datasets presented in Section \ref{sec:datasets}. By definition, a treatment is a combination of levels of experimental factors. Here, factors are configurable features of CoDyClust, listed in Table \ref{tab:app:factors} (which is an enriched version of Table \ref{tab:factors}). Therefore, a treatment represents a configuration of the clustering approach. We use binary or alphabetical IDs to denote factor levels and simply concatenate these IDs to identify a treatment. So, for example, the treatment \texttt{aaabab}, which corresponds to our final configuration recommendation, is defined as using segments of size 50 posts (level \texttt{a} for factors F1 and F2), disregarding constrained groups in representations (level \texttt{a} for F3), using the cosine dissimilarity on tf-idf representations (level \texttt{b} for F4), using complete linkage HAC (level \texttt{a} for F5) and using inactivity detection thresholds allowing early detection (level \texttt{b} for F6). More information about factor levels is given in Section \ref{sec:factors}.

\begin{table}[!htbp]
	\centering \small
	\begin{threeparttable}
		\captionsetup{width=\textwidth}
		\caption{Experimental Factors and their Levels}
		\label{tab:app:factors}
		\begin{tabular}{llrl}
			\toprule
			\multicolumn{2}{l}{\textbf{Factor}} & \multicolumn{2}{l}{\textbf{Level}} \\
			\textbf{ID} & \textbf{Name} & \multicolumn{1}{l}{\textbf{IDs}*} &  \textbf{Description}
			\\ \toprule
			\textbf{F1} & Size of the first & \texttt{\textbf{0}}, \texttt{\textbf{a}} & same size as other segments \\
			& segment & \texttt{\textbf{1}}, \texttt{\textbf{b}} & large (3k posts)
			\\ \specialrule{0.4pt}{1pt}{2pt}
			\textbf{F2} & Size of & \textbf{\texttt{0}}, \textbf{\texttt{a}} & \multirow{3}{*}{
				\begin{tabular}{@{}ll@{}}
					50 posts & \multirow{2}{*}{\textit{\hspace{1.5cm} Levels added subsequently:}}\\
					500 posts & \multirow{2}{*}{\hspace{1.5cm} 1, 10, 25, 100, 250 posts}\\
					1k posts &
				\end{tabular}
			} \\
			& subsequent & \textbf{\texttt{1}}, \textbf{\texttt{b}} &  \\
			& segments & \textbf{\texttt{c}} & 
			\\ \specialrule{0.4pt}{1pt}{2pt}
			\textbf{F3} & Constrained group & \textbf{\texttt{0}}, \textbf{\texttt{a}} & false (disregarded in representations)  \\
			& consideration & \textbf{\texttt{1}}, \textbf{\texttt{b}} & true (considered in representations)
			\\ \specialrule{0.4pt}{1pt}{2pt}
			\textbf{F4} & Dissimilarity & \textbf{\texttt{0}}, \textbf{\texttt{a}} & Jaccard on binary representations \\
			& measure & \textbf{\texttt{1}}, \textbf{\texttt{b}} & cosine on tf-idf representations \\
			& & \textbf{\texttt{c}} & adjusted cosine on tf-idf representations
			\\ \specialrule{0.4pt}{1pt}{2pt}
			\textbf{F5} & Clustering & \textbf{\texttt{a}} & complete linkage HAC \\
			& method & \textbf{\texttt{0}}, \textbf{\texttt{b}} & WPGMA (weighted average linkage) HAC \\
			& & \textbf{\texttt{c}} & single linkage HAC \\
			& & \textbf{\texttt{1}}, \textbf{\texttt{d}} & DBSCAN
			\\ \specialrule{0.4pt}{1pt}{2pt}
			\textbf{F6} & Inactivity & \textbf{\texttt{0}}, \textbf{\texttt{a}} & late detection {\footnotesize(thresholds: 0.0001 probability, 48 hours, 30k posts)}\\
			& detection & \textbf{\texttt{1}}, \textbf{\texttt{b}} & early detection {\footnotesize(thresholds: 0.05 probability, 24 hours, 15k posts)}
			\\ \bottomrule
		\end{tabular}
		\begin{tablenotes}
			\footnotesize
			\item [*] Level IDs are binary for fractional factorial designs, alphabetical otherwise.
		\end{tablenotes}
	\end{threeparttable}
\end{table}

In the preliminary and main phases of our experiments, we employed fractional factorial designs \cite{Montgomery2019}, investigating only a fraction of the possible treatments from full factorial designs. The subset of treatments tested is chosen in order to allow a proper estimation of the main effects and of lower-order interactions. We restricted the treatments in this subset to only two levels per factor, which explains why binary factor level IDs are used in that case.

\subsubsection{Preliminary Phase}

During the preliminary experimental phase, we repeatedly clustered the annotated Riot dataset with CoDyClust using, in turn, each node of the initial search grid (Section \ref{sec:HTsearch}) as hyperparameter values, across the entire dataset. During a processing, four internal CVIs were calculated every 1k posts and we compared each partitioning ultimately obtained to the manual annotation with external CVIs. From those results, we simulated and compared various ways of conducting the automatic hyperparameter tuning. Afterwards, we defined two strategies using an internal CVI to select hyperparameter values close to those that would be selected with external CVIs, which are not available in a live setting. To ensure that the strategies proposed work in a satisfactory way for any configuration of CoDyClust, we repeated these experiments for some representative treatments. Since inactivity detection is not performed during hyperparameter tuning, only factors F1 to F5 of Table \ref{tab:app:factors} applied in phase 1. We used a $2^{5-1}$ fractional factorial design, using only two levels per factor, to select 16 configurations suitably covering the treatment space.

\paragraph*{Outline of the Preliminary Phase}

\begin{description}
	\item [Goal:] To assist in the development of hyperparameter tuning strategies and to investigate potential internal CVIs.
	\item [Dataset:] Riot (a 24h segment at the end of this one-week long data stream was annotated).
	\item [Hyperparameters:] The complete initial hyperparameter search grid $H(t_0)$ is tested throughout the stream.
	\item [Factors:] F1 to F5 (not F6, because inactivity detection is not performed
	during hyperparameter tuning).
	\item [Treatments:]\mbox{}
	\begin{itemize}
		\item Total number of possible treatments (in the full factorial design):\\ $2 \times 3 \times 2 \times 3 \times 4 = 144$ treatments.
		\item Number of treatments tested:\\ $2^{5-1} = 16$ treatments from a two-level fractional factorial design.
		\item List of treatments tested (from \cite{Box2005}):
		\texttt{00000},
		\texttt{10001},
		\texttt{01001},
		\texttt{11000},
		\texttt{00101},
		\texttt{10100},
		\texttt{01100},
		\texttt{11101},
		\texttt{00011},
		\texttt{10010},
		\texttt{01010},
		\texttt{11011},
		\texttt{00110},
		\texttt{10111},
		\texttt{01111},
		\texttt{11110}.
	\end{itemize}
\end{description}

\subsubsection{Main phase}

The main experimental phase started with a screening step to identify non-significant interactions between factors using a fractional factorial design. Then, a simplified factorial experimental design was used to evaluate the effect of the six factors. After the factorial experiments, CoDyClust was compared to a baseline method through a more in-depth investigation of the effect of factor F2. 

\paragraph*{Outline of the Factorial Experiments}

\begin{description}
	\item [Goal:] To understand the effects of experimental factors and to recommend a treatment leading to valid clusters while remaining sufficiently fast and memory-efficient.
	\item [Datasets:] Riot (R), Protest (P), Public Transport (PT) and Airlines (A).
	\item [Hyperparameters:] Hyperparameter values are chosen after having processed 15k posts using, in turn, the ElbowS and the MinDB hyperparameter tuning strategy.\\
	\textit{Note}: Since the PT dataset contains 12 775 posts, the final selection of hyperparameter values for that dataset is conducted at the end of the stream instead of after having processed 15k posts. 
	\item [Factors:] F1 to F6.\\
	\textit{Note}: The PT dataset is too small to apply any of the levels of factor F6 since the two tested thresholds on the minimum number of posts processed before starting to detect inactivity are both larger than the size of the dataset (15k and 30k versus 12 775 posts). So inactivity detection is never performed with this dataset, whatever the treatment. Also, for the Riot dataset, only level \texttt{b} of factor F6 can be implemented, because the dataset contains 22 898 posts, which is more than 15k, but less than 30k. For that dataset, level \texttt{a} is replaced by ``no inactivity detection''.
	\item[Treatments:] Total number of possible treatments (in the full factorial design):\\ $2 \times 3 \times 2 \times 3 \times 4 \times 2 = 288$ treatments.
	\item [First Step --- Fractional Factorial Design:]\mbox{}
	\begin{itemize}
		\item Hyperparameter tuning strategy: A preliminary version of the MinDB strategy.
		\item Number of treatments tested:\\ $2^{6-1} = 32$ treatments from a two-level fractional factorial design.
		\item List of treatments tested (from \cite{Box2005}):
		\texttt{000001},
		\texttt{100000},
		\texttt{010000},
		\texttt{110001},
		\texttt{001000},
		\texttt{101001},
		\texttt{011001},
		\texttt{111000},
		\texttt{000100},
		\texttt{100101},
		\texttt{010101},
		\texttt{110100},
		\texttt{001101},
		\texttt{101100},
		\texttt{011100},
		\texttt{111101},
		\texttt{000010},
		\texttt{100011},
		\texttt{010011},
		\texttt{110010},
		\texttt{001011},
		\texttt{101010},
		\texttt{011010},
		\texttt{111011},
		\texttt{000111},
		\texttt{100110},
		\texttt{010110},
		\texttt{110111},
		\texttt{001110},
		\texttt{101111},
		\texttt{011111},
		\texttt{111110}.
	\end{itemize}
\end{description}

\smallskip

\noindent By fitting an analysis of variance (ANOVA) model on ranked-based inverse normal transformed silhouette values for each dataset, we detected that all interactions including factors F1 or F6 were negligible, for every dataset. So we defined a simplified version of the full-factorial design allowing the estimation of every two-way interaction involving F2, F3, F4 and F5, but none involving F1 or F6.

\begin{description}
	\item [Second Step --- Simplified Factorial Design:]\mbox{}
	\begin{itemize}
		\item Hyperparameter tuning strategies: ElbowS and MinDB (two independent experimental runs).
		\item Number of treatments tested: $ 3 \times 2 \times 3 \times 4 = 72$ treatments.
		\item List of treatments tested:
		\texttt{aaaaab},
		\texttt{aaaaca},
		\texttt{aaabba},
		\texttt{aaabdb},
		\texttt{aaacaa},
		\texttt{aaaccb},
		\texttt{aabaaa},
		\texttt{aabacb},
		\texttt{aabbbb},
		\texttt{aabbda},
		\texttt{aabcab},
		\texttt{aabcca},
		\texttt{abaabb},
		\texttt{abaada},
		\texttt{ababab},
		\texttt{ababca},
		\texttt{abacba},
		\texttt{abacdb},
		\texttt{abbaba},
		\texttt{abbadb},
		\texttt{abbbaa},
		\texttt{abbbcb},
		\texttt{abbcbb},
		\texttt{abbcda},
		\texttt{acaaaa},
		\texttt{acaacb},
		\texttt{acabbb},
		\texttt{acabda},
		\texttt{acacab},
		\texttt{acacca},
		\texttt{acbaab},
		\texttt{acbaca},
		\texttt{acbbba},
		\texttt{acbbdb},
		\texttt{acbcaa},
		\texttt{acbccb},
		\texttt{baaaba},
		\texttt{baaadb},
		\texttt{baabaa},
		\texttt{baabcb},
		\texttt{baacbb},
		\texttt{baacda},
		\texttt{bababb},
		\texttt{babada},
		\texttt{babbab},
		\texttt{babbca},
		\texttt{babcba},
		\texttt{babcdb},
		\texttt{bbaaab},
		\texttt{bbaaca},
		\texttt{bbabba},
		\texttt{bbabdb},
		\texttt{bbacaa},
		\texttt{bbaccb},
		\texttt{bbbaaa},
		\texttt{bbbacb},
		\texttt{bbbbbb},
		\texttt{bbbbda},
		\texttt{bbbcab},
		\texttt{bbbcca},
		\texttt{bcaabb},
		\texttt{bcaada},
		\texttt{bcabab},
		\texttt{bcabca},
		\texttt{bcacba},
		\texttt{bcacdb},
		\texttt{bcbaba},
		\texttt{bcbadb},
		\texttt{bcbbaa},
		\texttt{bcbbcb},
		\texttt{bcbcbb},
		\texttt{bcbcda}.\\
		\textit{Note}:  This simplified factorial design is balanced (up to second-order combination of factor levels).
	\end{itemize}
\end{description}

\medskip

\paragraph*{Outline of the Baseline Comparison and Segment Size Investigation}

\begin{description}
	\item [Goal:] To compare CoDyClust to a baseline method and to further study the effect of the size of subsequent segments.
	\item [Datasets:] Riot (R), Protest (P), Public Transport (PT) and Airlines (A).
	\item [Hyperparameters:] Their values are chosen after having processed 15k posts using the ElbowS hyperparameter tuning strategy.
	\item [Factor Levels:]\mbox{}
	\begin{itemize}
		\item Factors F1 and F3 to F6 are fixed to their recommended levels after the factorial experiments (see Section \ref{sec:recommend}): F1=\texttt{a}, F3=\texttt{a}, F4=\texttt{b}, F5=\texttt{a}, F6=\texttt{b}.
		\item Level tested for factor F2: 1 (corresponding to a baseline method), 10, 25, 50, 100, 250, 500 (corresponding to treatment \texttt{ababab} tested in the factorial experiments) and 1000 posts.
	\end{itemize}
\end{description}

\subsubsection{Supplementary Phase}

In a supplementary experimental phase, we performed a few full-batch clusterings that we could compare to incremental clustering with CoDyClust configured as recommended after the main experimental phase, or with a configuration almost as good as the recommended one. During the full-batch clustering of an entire stream, all data instances in the stream are processed at the same time. Therefore, there is no segment cutting (factors F1 and F2) and no inactivity detection (factor F6) to archive part of the data. Only the levels of factors F3, F4 and F5 can vary.

\paragraph*{Outline of the Supplementary Phase}

\begin{description}
	\item [Goal:] To compare the performances of incremental clustering (CoDyClust) to those of full-batch clustering.
	\item [Datasets:] Riot (R), Protest (P), Public Transport (PT) and Airlines (A).
	\item [Hyperparameters:] Per dataset and full-batch treatment, a clustering was performed using, in turn, each hyperparameter values in the truncated search grid $H(t_1)$ obtained after stage 1 of hyperparameter tuning for an incremental treatment using the same levels for factors F3 to F5 than the full-batch treatment under investigation (interval of \texttt{Threshold} values tested per dataset : Riot = [0.15 or 0.16, to 0.97 or 0.98], Protest = [0.26 or 0.28, to 0.97 or 0.98], PT = [0.48, to 0.98], Airlines = [0.47 or 0.48, to 0.98]). The partitions obtained with full-batch clustering were compared to partitions obtained with incremental clustering using hyperparameter values selected with the ElbowS hyperparameter tuning strategy. 
	\item [Factor Levels:]\mbox{}
	\begin{itemize}
		\item Factors F1, F2 and F6 do not apply (no segments cutting and no inactivity detection needed for a full-batch clustering).
		\item Levels tested for Factors F3, F4 and F5:
		\begin{itemize}
			\item F3: \texttt{a} (recommended level) and \texttt{b} (a level that performed almost as well as the recommended level since the effect of factor F3 is very weak)
			\item F4: \texttt{b} (recommended level)
			\item F5: \texttt{a} (recommended level) and \texttt{b} (a level that performed almost as well as the recommended level)
		\end{itemize}
	\end{itemize}
	\item [Full-batch Treatments:]
	\texttt{--aba-},
	\texttt{--abb-},
	\texttt{--bba-},
	\texttt{--bbb-}.
	\item [Comparable Incremental Treatments:]
	\{\texttt{baabaa}, \texttt{ababab}, \texttt{bcabab}\},
	\{\texttt{aaabba}, \texttt{acabbb}, \texttt{bbabba}\}, 
	\{\texttt{abbbaa}, \texttt{babbab}, \texttt{bcbbaa}\},
	\{\texttt{aabbbb}, \texttt{acbbba}, \texttt{bbbbbb}\}.
\end{description}

\bigskip

\subsection{Additional Experimental Results}

\medskip

\subsubsection{Preliminary Phase}\label{app:prelim_phase}

We selected two treatments out of the 16 tested in phase 1 to report results here: treatments \texttt{01010} and \texttt{11101}, which exhibit typical behaviors for the treatments showing the best and the poorest performances in terms of clustering validity, respectively. In the following, we first present results for each of these two treatments, and then we interpret these results.

\paragraph*{Results for Treatment \texttt{01010}}
\mbox{}\\ \vspace{-6pt}

\begin{figure}[!hbtp]
	\centering
	\includegraphics[width=0.65\linewidth]{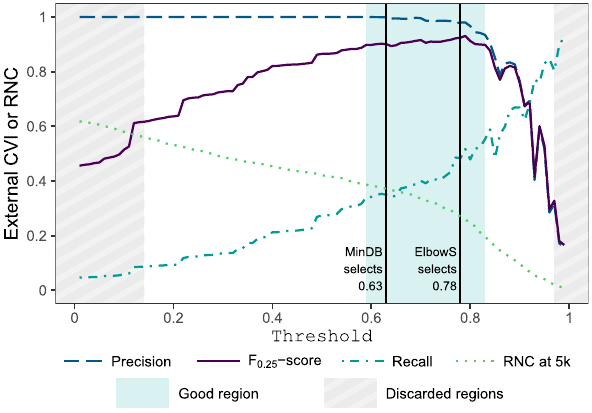}
	\caption{Relation between an external CVI or the RNC and the \texttt{Threshold} for treatment \texttt{01010} applied to the Riot dataset. Nodes discarded after stage 1 of hyperparameter tuning are shaded in grey. The region containing \texttt{Threshold} values leading to a good F\textsubscript{0.25}-score is highlighted in green. \texttt{Threshold} values selected by the tuning strategies ElbowS and MinDB are indicated with a vertical line.}
	\label{fig:ph1eCVI01010}
\end{figure}

\begin{figure}[!htbp]
	\centering
	\includegraphics[width=\linewidth]{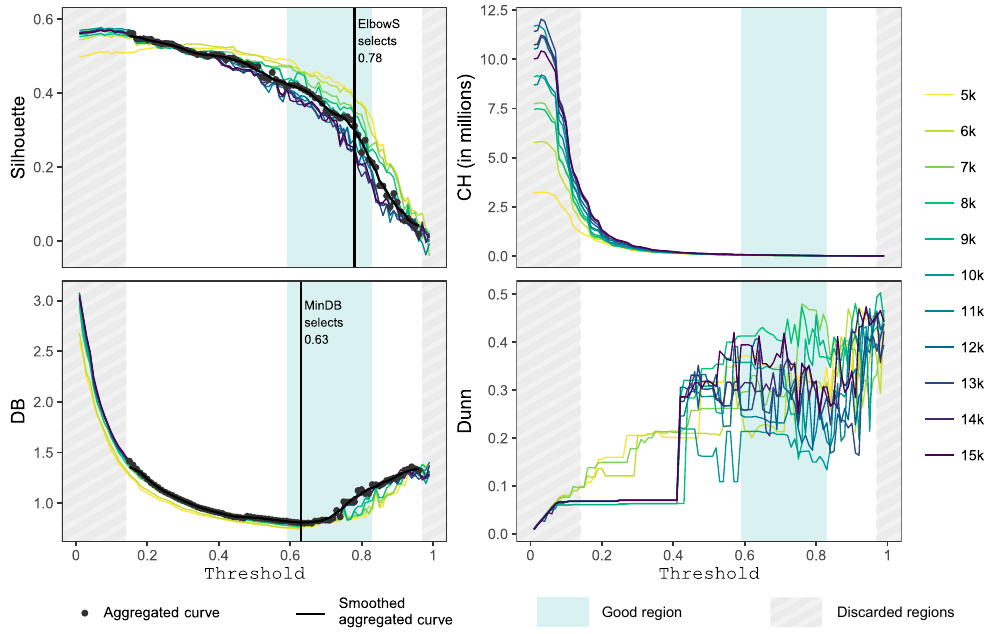}
	\caption{Relation between an internal CVI and the \texttt{Threshold} for treatment \texttt{01010} applied to the Riot dataset. Dots are the results of aggregating the 11 curves during hyperparameter tuning with the ElbowS and MinDB strategies, and black lines are the smoothed aggregated curves. Again, \texttt{Threshold} values selected by the tuning strategies ElbowS and MinDB are indicated with a vertical line.}
	\label{fig:ph1iCVI01010}
\end{figure}

Treatment \texttt{01010}, as its ID indicates, uses segments of size 500 posts (F1, F2), disregards constrained groups in representations (F3), uses the cosine dissimilarity on tf-idf (F4) and WPGMA HAC (F5). Because of the use of HAC, which as only one hyperparameter (the \texttt{Threshold}), the initial search grid employed for hyperparameter tuning is in 1D. Figure \ref{fig:ph1eCVI01010} shows the precision, recall, and the F\textsubscript{0.25}-score obtained for each grid node using treatment \texttt{01010}, which allows us to define a \textit{good region} where the F\textsubscript{0.25}-score is at its highest. For this treatment, we obtained F\textsubscript{0.25}-score values higher than 0.89 for \texttt{Threshold} values between 0.59 and 0.83, inclusively. Any value of \texttt{Threshold} selected by a hyperparameter tuning strategy that falls within this region would be considered satisfactory. Figure \ref{fig:ph1eCVI01010} also shows, for each grid node, the Relative Number of Clusters (RNC) obtained after the processing of 5k posts, which is used to narrow down the search grid after the first stage of hyperparameter tuning; hence the identification of \textit{discarded regions} in the figure. Furthermore, Figure \ref{fig:ph1iCVI01010} shows tools that a hyperparameter tuning strategy could use for the final selection of a single node in the search grid : internal CVI values at grid points, calculated every 1k posts from 5k to 15k posts while processing the Riot stream with treatment  \texttt{01010}. To choose a node, these internal CVI curves are aggregated using a statistic specific to each hyperparameter tuning strategy (see Appendix \ref{app:HTS}). Some of the results of the calculations performed to aggregate the curves with the tuning strategy ElbowS and MinDB are presented in Figure \ref{fig:ph1iCVI01010}. 

\paragraph*{Results for Treatment \texttt{11101}}
\mbox{}\\  \vspace{-6pt}

\begin{figure}[!htbp]
	\centering
	\includegraphics[width=\linewidth]{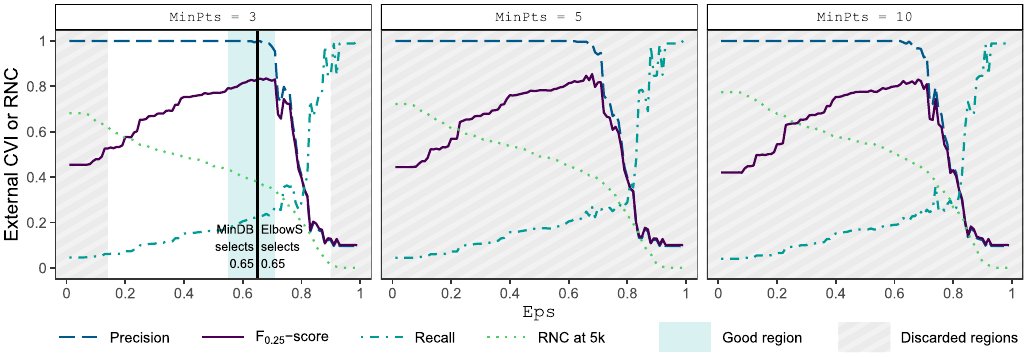}
	\caption{Relation between an external CVI or the RNC and \texttt{Eps}, conditionally on the value of \texttt{MinPts}, for treatment \texttt{11101} applied to the Riot dataset. Nodes discarded after stage 1 of hyperparameter tuning are shaded in grey. The region containing \texttt{Eps} values leading to a good F\textsubscript{0.25}-score when \texttt{MinPts} = 3 is highlighted in green. \texttt{Eps} values selected by the tuning strategies ElbowS and MinDB are indicated with a vertical line.}
	\label{fig:ph1eCVI11101}
\end{figure}

\begin{figure}[!htbp]
	\centering
	\includegraphics[width=\linewidth]{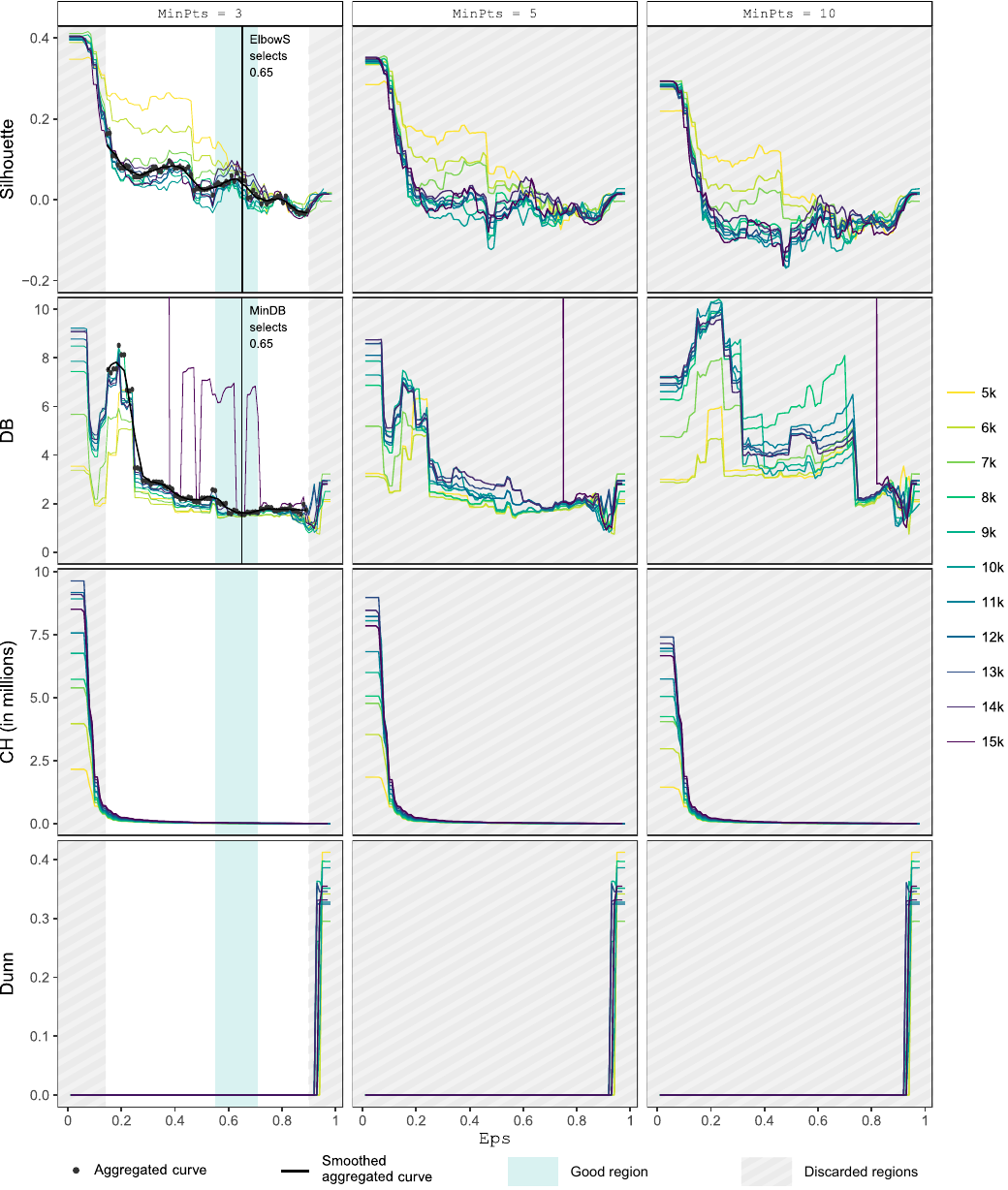}
	\caption{Relation between an internal CVI and the \texttt{Eps}, conditionally on the value of \texttt{MinPts}, for treatment \texttt{11101} applied to the Riot dataset. Dots are the results of aggregating the 11 curves during hyperparameter tuning with the ElbowS and MinDB strategies, and black lines are the smoothed aggregated curves. Again, \texttt{Eps} values selected by the tuning strategies ElbowS and MinDB are indicated with a vertical line.}
	\label{fig:ph1iCVI11101}
\end{figure}

We present results for treatment \texttt{11101}, which configures CoDyClust to use a larger first segment (F1) and subsequent segments of size 500 posts (F2), to consider constrained groups in representations (F3), to use the Jaccard dissimilarity (F4) and DBSCAN (F5). Since DBSCAN has two hyperparameter (\texttt{Eps} and \texttt{MinPts}), hyperparameter tuning for treatment \texttt{11101} starts with a 2D initial search grid. Figure \ref{fig:ph1eCVI11101} shows external CVIs and Figure \ref{fig:ph1iCVI11101} internal CVIs versus hyperparameter values (\texttt{Eps} on the x-axis, \texttt{MinPts} through facet plots). RNC values are also presented in Figure \ref{fig:ph1eCVI11101} because it is used to discard \texttt{Eps} values during the first grid reduction. Two \texttt{MinPts} values are also discarded during the reduction of the search grid (see Appendix \ref{app:nodeselect}). For treatment \texttt{11101}, \texttt{MinPts} values 5 and 10 are discarded, so the hyperparameter tuning selects 3 as the value for \texttt{MinPts}. Also, the \texttt{Eps} values leading to the highest F\textsubscript{0.25}-scores for treatment \texttt{11101} when \texttt{MinPts} is equal to 3 (that is, F\textsubscript{0.25}-scores of 0.79 or higher), are those ranging from 0.55 to 0.71, inclusively. Therefore, the \textit{good region} highlighted in Figures \ref{fig:ph1eCVI11101} and \ref{fig:ph1iCVI11101} lies between these \texttt{Eps} values. Here, both strategies lead to the selection of the same \texttt{Eps} value, 0.65, which coincide very well with the F\textsubscript{0.25}-score peak. 

\bigskip

\newpage

\paragraph*{Discussion About Results}
\mbox{}\\ \vspace{-6pt}

In this section, we present findings from the preliminary experimental phase that influenced our choices in the development of hyperparameter tuning strategies (explanations refer to Figures \ref{fig:ph1eCVI01010}, \ref{fig:ph1iCVI01010}, \ref{fig:ph1eCVI11101}, and \ref{fig:ph1iCVI11101}).

\paragraph*{The RNC is a good indicator of non-promising values of the continuous hyperparameter.} 
\mbox{}\\ \vspace{-6pt}
 
The values of the HAC hyperparameter \texttt{Threshold} or the DBSCAN hyperparameter \texttt{Eps} associated with the highest or the lowest RNC values do not have the potential to lead to useful clusterings.
Low values of \texttt{Threshold} or \texttt{Eps} lead to many clusters (high RNC), making it difficult to gather groups that should be together, thus giving low recall. On the other hand, high values of \texttt{Threshold} or \texttt{Eps} form too few clusters (low RNC) to allow the separation of units that do not belong together, resulting in low precision (e.g., Figures \ref{fig:ph1eCVI01010} and \ref{fig:ph1eCVI11101}). So not enough or too much aggregation is not advisable and the RNC is useful to discard non-promising nodes of the search grid for all of the dissimilarity-based clustering methods investigated.

\paragraph*{The impact of \texttt{MinPts} on the clustering quality is modest compared to the impact of \texttt{Eps}.}
\mbox{}\\ \vspace{-6pt}

Curves for any of the indices calculated in phase 1 of experiments versus \texttt{Eps} values do not differ much between the three tested values of \texttt{MinPts} (e.g., Figures \ref{fig:ph1eCVI11101} and \ref{fig:ph1iCVI11101}). This trend is observed for all treatments in phase 1 using DBSCAN. So we deduce that \texttt{MinPts} do not affect performance indices a lot compared to \texttt{Eps}. Selecting only one \texttt{MinPts} value at the end of stage 1 of hyperparameter tuning is a safe way to reduce computational time.

\paragraph*{CH and Dunn indices are unhelpful for hyperparameter tuning.} 
\mbox{}\\ \vspace{-6pt}

Looking at Figures \ref{fig:ph1iCVI01010} and \ref{fig:ph1iCVI11101}, showing internal CVIs results for treatments \texttt{01010} and \texttt{11101}, we can see why CH and Dunn indices were quickly declared unhelpful for hyperparameter tuning, and also for a proper evaluation of the clustering internal validity.

First, the \texttt{Threshold} or \texttt{Eps} values where the CH index curves reach their maxima tend to be too much towards 0, where recall is at its lowest. In the region of good precision-recall trade-off, the CH curves are steadily decreasing (which we could observe in Figures \ref{fig:ph1eCVI11101} and \ref{fig:ph1iCVI11101} if we reduced the scale of the y-axis ), not offering any specific feature enabling the selection of a point. Note that the CH index has a range of values sensitive to the range of the dissimilarity it is calculated from, so its scale varies across segments.

Concerning the Dunn index, its behavior sometimes becomes quite erratic for the largest \texttt{Threshold} or \texttt{Eps} values (e.g., Figure \ref{fig:ph1iCVI01010}). At the opposite of what we observe for the CH index, the continuous hyperparameter values leading to the maxima in Dunn index curves are often close to 1, where the precision is too low.

Altogether, for both CH and Dunn curves, we almost never observe an optimum, nor an elbow, in the region of good precision-recall trade-off. So we conclude that the typical behaviors of these two indices make them unfit for the selection of optimal hyperparameter values. This leaves only two internal CVIs for hyperparameter tuning: the silhouette and DB indices.

\paragraph*{Silhouette curves show a good stability.} 
\mbox{}\\ \vspace{-6pt}

As observed for treatments \texttt{01010} and \texttt{11101} (Figures \ref{fig:ph1iCVI01010} and \ref{fig:ph1iCVI11101}), silhouette curves never exhibit extreme changes between two consecutive values of the continuous hyperparameter (only moderate local variations), nor do they change too much over time. Therefore, aggregating silhouette measures with the median, a simple statistic taking into account the central tendency of the values but ignoring their dispersion, works well.

\paragraph*{DB curves are sometimes jittery.} 
\mbox{}\\ \vspace{-6pt}

Results for treatment \texttt{11101} illustrate the fact that DB curves sometimes contain jumps created by consecutive continuous hyperparameter values giving very different values of the DB index (e.g., the curve after 15k posts in Figure \ref{fig:ph1iCVI11101}). For that reason, a statistic taking into account both the central tendency and the dispersion of repeated DB measures (the second largest value, acting as an upper bound of a confidence interval for the median) was chosen to aggregate DB values for each node of the search grid.

\paragraph*{We have enough information after processing 15k posts to select hyperparameter values.} 
\mbox{}\\ \vspace{-6pt}

The silhouette curves across segments seem to stabilize after 10k to 15k posts for all treatments tested. However, for the DB index, it is hard to judge when the curves between segments become more alike because of the jumps phenomenon observed for certain treatments, such as treatment \texttt{11101}. Still, it seems reasonable to end the second hyperparameter search stage after 15k posts, which keeps hyperparameter tuning fast while being long enough to properly assess performances of the candidate values. By measuring an internal CVI at the end of stage 1 and every 1k posts during stage 2, we get 11 repeated measures by the end of stage 2. This is enough to evaluate the central tendency and the dispersion of the measures, then to select good hyperparameter values from it.

\paragraph*{Silhouette curves present a downward elbow in the region of good precision-recall trade-off, not a maximum.} 
\mbox{}\\ \vspace{-6pt}

For treatments tested in our preliminary experimental phase on the Riot dataset, we always observe maxima in silhouette curves around a \texttt{Threshold} or \texttt{Eps} value of 0.1. So these maxima occur far below the position of the F\textsubscript{0.25}-score peak, which is always located beyond a \texttt{Threshold} or \texttt{Eps} value of 0.6  in our experiments. However, an elbow where the descent of the silhouette curves accelerates is found near the F\textsubscript{0.25}-score peak. Therefore, locating that elbow seems to be a good way to select a value for the continuous hyperparameter.

\bigskip

\paragraph*{Comparison of Hyperparameter Tuning Strategies} 
\mbox{}\\ \vspace{-6pt}

Hyperparameter tuning with strategies ElbowS and MinDB is illustrated to some extent in Silhouette and DB plots of Figures \ref{fig:ph1iCVI01010} and \ref{fig:ph1iCVI11101}. Note that the selection criteria for both strategies were defined in order to avoid overfitting the data, so they favor stable tendencies over punctually optimal results. For treatments \texttt{01010} and \texttt{11101}, the strategies ElbowS and MinDB both succeed in selecting a \texttt{Threshold} or \texttt{Eps} value within the region of good precision-recall trade-off. We also compared the \texttt{Threshold} or \texttt{Eps} value selected during tuning to the value where the maximum F\textsubscript{0.25}-score is located for each of the 16 treatments tested in the preliminary experimental phase. With MinDB, the chosen value is always below the argument of the maximum in F\textsubscript{0.25}-scores, by an average distance of 0.0825. The value chosen by ElbowS tends to be to closer to this argmax, with an average distance of 0.0556, and it is located both to the right and to the left of it. These results give us even more reasons to favor the use of the ElbowS strategy over MinDB (other arguments are provided in Section \ref{sec:res:hts}).

\bigskip

\subsubsection{Supplementary Phase}\label{app:supp_phase}

To compare incremental and full-batch clustering in the supplementary phase, pairs of comparable partitions have been formed, each containing a partition obtained incrementally and its full-batch counterpart. For a partition obtained in full-batch mode to be considered the counterpart of a partition obtained incrementally, it must come from a clustering using the same levels for factor F3, F4 and F5, and it must contain approximately the same number of clusters (active or inactive for incremental clustering). In this way, we control for any potential effect of the number of clusters on the measured response variables.

\paragraph*{Similarity Between Incremental and Full-Batch Partitions}
\mbox{}\\ \vspace{-6pt}

To measure the closeness or similarity between an incremental partition and its paired full-batch partition, we used an F\textsubscript{1}-score calculated considering the full-batch partition as the truth (instead of manual annotations). From that measure, we could evaluate whether some levels of factors F1, F2 and F7 are more likely than others to reproduce a full-batch clustering. The medians of F\textsubscript{1}-scores obtained are reported in Table \ref{tab:fullbatchF1}. Logically, the magnitude of these F\textsubscript{1}-scores decreases as the size of the dataset increases. F\textsubscript{1}-scores obtained are around 0.33 for the smallest dataset, Public Transport, and around 0.04 for the largest, Airlines.

\bigskip

\begin{table}[!hbtp]
	\centering \small
	\begin{threeparttable}
		\centering
		\captionsetup{width=\textwidth}
		\caption{Median values\tnote{a} of F\textsubscript{1}-scores measuring how partitions obtained incrementally are close to their corresponding partitions obtained in full-batch mode.}
		\label{tab:fullbatchF1}
		\begin{tabular}{llll|cccc}
			\toprule
			\multicolumn{2}{l}{\textbf{Factor}} & \multicolumn{2}{l|}{\textbf{Levels}} & & & \textbf{Public} & \\
			\textbf{ID} & \textbf{Name} & \textbf{ID} & \textbf{Description} & \textbf{Riot} & \textbf{Protest} & \textbf{Transport} & \textbf{Airlines} \\ \toprule
			\textbf{F1} & Size of the & \textbf{\texttt{a}} & same size as others & 0.246 & 0.119 & 0.329 & 0.046 \\
			& first segment & \textbf{\texttt{b}} & 3k posts & 0.253 & 0.148 & 0.354 & 0.045 \\
			\midrule
			\textbf{F2} & Size of & \textbf{\texttt{a}} & 50 posts & \textit{0.228} & 0.110 & \textit{0.056} & 0.035 \\
			& subsequent & \textbf{\texttt{b}} & 500 posts & 0.253 & 0.129 & 0.329 & 0.045 \\
			& segments & \textbf{\texttt{c}} & 1k posts &  \underline{0.299} & 0.154 & \underline{0.462} & 0.057 \\
			\midrule
			\textbf{F6} & Inactivity & \textbf{\texttt{a}} & later detection & 0.241\tnote{b} & 0.127 & -\tnote{c} & 0.043 \\
			& detection & \textbf{\texttt{c}} & earlier detection & 0.258 & 0.135 & - & 0.058 \\ \bottomrule
		\end{tabular}
		\begin{tablenotes}
			\footnotesize
			\item [a] A value underlined for a factor within a column means that the factor effect on the response variable measured on the given dataset is significant according to a Kruskal-Wallis test at the 5\% significance level. The value underlined is the largest one and the one in italics the smallest one.
			\item [b] For the Riot dataset, level \texttt{a} of factor F6 is defined as ``no inactivity detection'' instead of ``late inactivity detection''.
			\item [c] For the Public Transport dataset, the effect of factor F6 could not be evaluated (see Section \ref{sec:factors}).
		\end{tablenotes}
	\end{threeparttable}
\end{table}

The median values of F\textsubscript{1}-scores for factors F1 and F6 do not vary enough between levels to conclude that there is a significant effect of these factors on the similarity between incremental and full-batch clustering with the small number of repetitions we have here (12 pairs of partitions). Factor F2, on the other hand, shows a significant effect for the two smallest dataset: larger segments are associated with incremental partitions more similar to full-batch partitions than smaller segments. This result confirms an intuition we had that the larger the segments, the closer incremental and full-batch partitions should be, so it is an indication that the segment division operates as expected.

\paragraph*{Performance Comparison Between Incremental and Full-Batch Clustering}
\mbox{}\\ \vspace{-6pt}

\begin{figure}[!htbp]
	\centering
	\includegraphics[width=\linewidth]{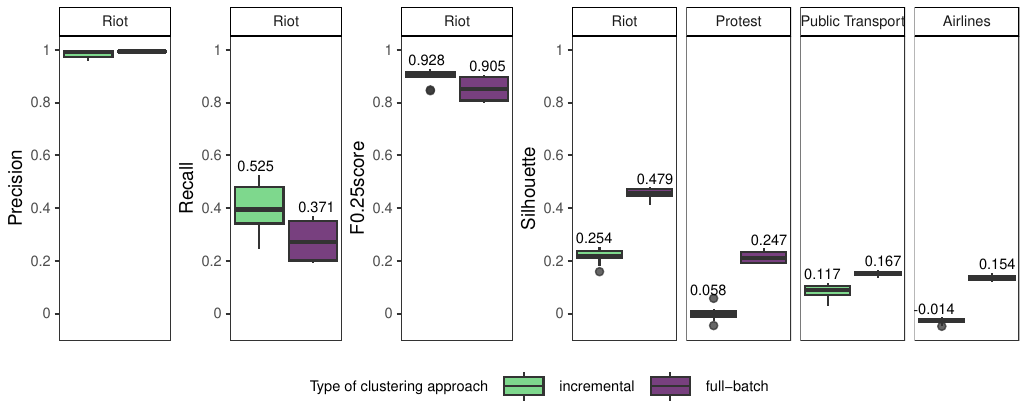}
	\caption{Distribution of external CVIs (using the manual annotations as the true partition) and silhouette values obtained for pairs of corresponding incremental and full-batch partitions.}
	\label{fig:CVIsdistribution}
\end{figure}

Still using the same pairs of corresponding incremental and full-batch partitions, we compared their performances in terms of external an internal cluster validity. Here, external CVIs are back to being calculated using manual annotations as the true partition. Figure \ref{fig:CVIsdistribution} presents the comparison results using boxplots.

\subparagraph*{External CVIs:} Full-batch clustering leads to precision values even better than those of incremental clustering, but much worse recall values. Combining precision and recall into an F\textsubscript{0.25}-score, we obtain an overall slightly worse external cluster validity performance of full-batch than incremental clustering, even if the F\textsubscript{0.25}-score gives more weight to the precision than to the recall. A potential explanation for that result is that, in the incremental processing, the clustering focuses on the most recent segments and old inactive groups are not even considered (they are archived). This focus on present time might be beneficial when trying to reproduce a manual clustering created completely ignoring the posts published before the annotated window of data (for the Riot stream, the last 24h).

\subparagraph{Internal CVI:} As expected, full-batch clustering creates clusters that tend to be more compact and well separated than those formed with incremental clustering. Indeed, the median of silhouette values for full-batch clustering is higher than the median of silhouette values for incremental clustering, for all datasets. The difference between those medians is smaller for the Public Transport than for other dataset, which makes sense since no inactivity detection was performed during the incremental clustering of this small dataset. Archiving posts is necessary due to limited processing time and bounded computer memory, but it can only be detrimental on the separation between clusters, as it prevents a new posts to be put in an archived cluster even if it is very similar to that cluster (it could even cause posts from the same group of reposts, so having the exact same text, to be separated).

\bigskip

\paragraph*{Summary and Comparison with Results from Other Experimental Phases}
\mbox{}\\ \vspace{-6pt}

In summary, on the one hand, the larger the segments, the more similar incremental and full-batch partitions are for small datasets. On the other hand, full-batch clustering tends to lead to worse external validity than incremental clustering (but better silhouette). These results are consistent with those of the segment size investigation conducted during the main experimental phase, in which the largest segment sizes yielded the worst recall values.

\bigskip

\subsection{Recommended Configuration}\label{app:recomm_config}

In Sections \ref{sec:res_fac} and \ref{sec:res_baseline}, we recommend a configuration for CoDyClust. This configuration employs the ElbowS hyperparameter tuning strategy, all segments of size between 20 and 70 posts, constrained groups disregarded in representations, cosine dissimilarity on tf-idf representations, complete linkage HAC and detecting inactivity early. As mentioned in the paper, the annotated data restricted to unconstrained groups and relevant labels contain 992 groups aggregated into 79 manual clusters, also called tags. In the automatic partition obtained with CoDyClust configured as recommended and using segments of size 25, these 992 groups are distributed into 217 clusters, which is much more than the number of tags. Measuring external CVIs for this partition, we obtain a nearly perfect precision of 0.997, but a recall of 0.536, giving a very satisfactory F\textsubscript{0.25}-score of 0.949 (these results are reported in Table \ref{tab:segsize}.) 

\begin{figure}[!htbp]
	\centering
	\includegraphics[width=\linewidth]{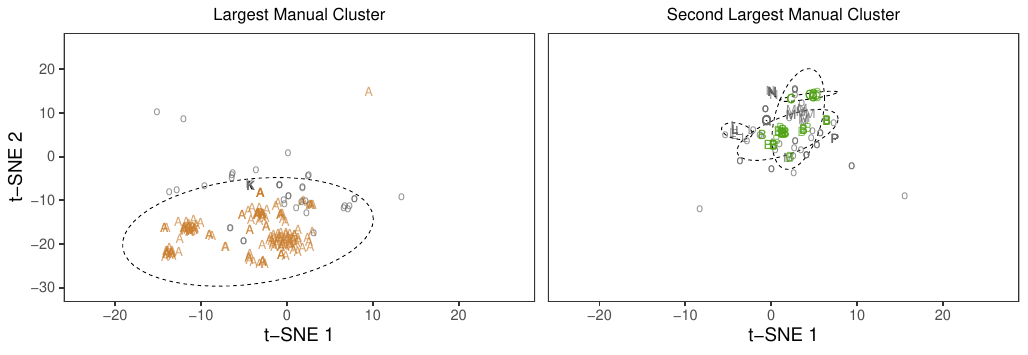}
	\caption{2D representation with t-SNE of the two largest manual clusters. Letters and dotted-line ellipses identify different automatic clusters, except for the letter ``o'' which is used for all groups belonging to an automatic cluster with a size less than 5. Colored letters represent groups put into one of the ten largest automatic clusters (which are also represented in Figure \ref{fig:tsnep}) whereas letters in grey represent groups dispersed by CoDyClust into smaller clusters.}
	\label{fig:tsner}
\end{figure}

To visualize some clusters in two dimensions, we took a subset of the annotated groups, built a document-term matrix containing tf-idf weights for them (using document frequencies calculated with the entire Riot stream), then used t-distributed Stochastic Neighbor Embedding (t-SNE) \cite{Van2008} with the cosine dissimilarity to obtain 2D coordinates representing the groups. The subset of 543 annotated groups chosen for visualization were those that either fell into one of the ten largest clusters in the automatic partition obtained with CoDyClust configured as recommended and using segments of size 25 (displayed in Figure \ref{fig:tsnep}), or into one of the two largest manual clusters (displayed in Figure \ref{fig:tsner}).

Figure \ref{fig:tsnep} shows that almost all annotated groups belonging to one of the ten largest automatic clusters are agglomerated with other groups having the same manual tag. Only 2 groups among the 543 represented are wrongly put in an automatic cluster containing other groups that do not have the same manual tag as them. Also, two of the automatic clusters in Figure \ref{fig:tsnep} are actually associated with the same tag, but the 8 other clusters are associated with distinct dominant tags. This illustrates the excellent precision that CoDyClust can achieve. When well configured, if CoDyClust places two groups in the same cluster, they almost always really belong together. 

However, one must be aware that CoDyClust rarely places all groups referring to the same topic into a single cluster, which explains the relatively low recall values it obtains. We show in Figure \ref{fig:tsner} two examples of manual clusters ($\approx$ topics) that were fragmented into many automatic clusters. Still, for someone trying to be aware of the most actively discussed topics in a microblog stream, it is not much of a problem if a cluster do not contain every post on a topic. Our priority is to avoid clustering together posts not on the same topic and CoDyClust configured as recommended almost never makes that mistake.

\end{document}